\documentclass[journal]{IEEEtran}
\usepackage{amsmath,amssymb,mathtools,bm,booktabs,array,graphicx,cite,url}
\usepackage[dvipsnames]{xcolor}
\usepackage{tikz}
\usepackage{algorithm}
\usepackage{algpseudocode}
\usetikzlibrary{arrows.meta,positioning,calc}
\usepackage[hidelinks]{hyperref}
\newcommand{\ii}{\mathrm{i}}\newcommand{\Oh}{\mathcal{O}}\newcommand{\tOh}{\widetilde{\mathcal{O}}}
\newcommand{\Tr}{\operatorname{Tr}}
\newcommand{\E}{\mathbb{E}}
\newcommand{\CN}{\mathcal{CN}}
\newcommand{\ket}[1]{\left|#1\right\rangle}
\newcommand{\bra}[1]{\left\langle#1\right|}
\newcommand{\braket}[2]{\left\langle#1\middle|#2\right\rangle}
\newcommand{\norm}[1]{\lVert#1\rVert}
\newcommand{\Rhat}{\widehat{\bm R}}
\newcommand{\aNF}{\bm a}
\newcommand{\Ps}{\bm P_{\rm s}}
\newcommand{\Pn}{\bm P_{\rm n}}
\newcommand{\snr}{\varrho}
\newcommand{\Fm}{\bm F}
\newcommand{\Jm}{\bm J}
\newcommand{\NMSE}{\mathrm{NMSE}}
\newcommand{\HS}{HS-QSPARSE}
\newcommand{\SSQ}{SS-QSPARSE}

\newtheorem{lemma}{Lemma}
\newtheorem{theorem}{Theorem}
\algrenewcommand\algorithmicrequire{\textbf{Input:}}
\algrenewcommand\algorithmicensure{\textbf{Output:}}

\title{Q-SPARSE: Quantum Subspace Projection with Spectral Filtering for Unknown Eigenstates in Near-Field Range-Angle Estimation}

\author{
Mostafizur~Rahaman~Laskar$^{*}$,~\IEEEmembership{Senior~Member,~IEEE},
Sajad~Daei,~\IEEEmembership{Senior~Member,~IEEE},
G\'{a}bor~Fodor,~\IEEEmembership{Fellow,~IEEE},
and~Mikael~Skoglund,~\IEEEmembership{Fellow,~IEEE}%
\thanks{This work was supported by the European Union under the MULTIPLY-6G project (No.~101293106) and the QUEST-6G project (No.~101292676). G.~Fodor was also supported by the Swedish Foundation for Strategic Research (SSF) grant FUS21-0004 for the SAICOM project. A preliminary version of this work, restricted to the soft-threshold estimator and without the error analysis, the bounds, the complexity model, and the hardware experimental results, is reported in \cite{Laskar2026QSPARSEconf}.}%
\thanks{M.~R.~Laskar, S.~Daei, G.~Fodor, and M.~Skoglund are with Information Science and Engineering, KTH Royal Institute of Technology, Stockholm, Sweden. G.~Fodor is also with Ericsson, Sweden. M.~R.~Laskar was on sabbatical leave from IBM Research during this work. The views expressed are those of the authors and do not reflect the official policy or position of the affiliated organizations.}%
\thanks{$^{*}$Corresponding author's email: morl@kth.se}}

\begin{document}\maketitle

\begin{abstract}
Joint range and angle estimation with large antenna arrays is a central problem in near-field integrated sensing and communications (ISAC). Near-field multiple signal classification (NF-MUSIC) achieves super-resolution estimates of these parameters based on eigenvalue decomposition of the sample covariance matrix, at a computational cost that grows with the array size and the grid resolution. Quantum phase estimation (QPE) resolves the eigenvalues of a covariance matrix when an eigenstate is loaded into its input register and a unitary that encodes the matrix can be applied under control. In general, such eigenstates are unknown, and preparing them is a central bottleneck. We propose Q-SPARSE, a quantum subspace projection with spectral filtering that needs no prior knowledge of the eigenstates. It uses the spherical-wave steering state of each candidate location as the QPE input and evaluates its signal-subspace weight through a spectral filter on the phase register. There are two variants: the hard-threshold variant shares the maximizer of normalized MUSIC, and the soft-threshold variant applies a logistic filter. We derive the finite-qubit pseudo-spectrum, its noise-only distribution, and the qubit and shot requirements that preserve the spectral peaks. We show that the quantum processing preserves the Fisher information of the snapshots, so that the stochastic Cram\'er-Rao bound (CRB) remains the fundamental limit, and that the quantum Cram\'er-Rao bound (QCRB) of the Q-SPARSE readout exceeds the CRB by an explicit finite-shot term. A complexity analysis identifies the conditions under which the quantum cost is lower than that of NF-MUSIC. Simulations over a range of signal-to-noise ratios (SNRs) show accuracy comparable to that of NF-MUSIC, and an experiment on IBM quantum hardware demonstrates multi-source azimuth estimation.
\end{abstract}


\section{Introduction}
\label{sec:intro}

\IEEEPARstart{S}{uper-resolution} estimation of source parameters is a key enabler of near-field integrated sensing and communications (ISAC). With large antenna arrays and high carrier frequencies, the sources lie inside the radiative near field. The spherical wavefront gives a phase profile that depends jointly on angle and range \cite{Wang2023NFISAC}. Therefore, the estimation problem is naturally posed as a two-dimensional search over a polar-domain manifold.

Subspace methods are the conventional benchmark in classical super-resolution parametric estimation \cite{Stoica2001SCRB}. Multiple signal classification (MUSIC) exploits the orthogonality between a candidate steering vector and the noise subspace of the covariance matrix \cite{Schmidt1986MUSIC}. Near-field MUSIC (NF-MUSIC) replaces the plane-wave response with a spherical-wave response and searches over range and angle jointly \cite{Huang1991NearField}. Polar-domain dictionaries \cite{Cui2022Polar}, lifted and off-grid super-resolution methods \cite{Daei2025ISAC,daei2026living}, and near-field boundary characterizations \cite{Daei2025Boundary} address the same nonlinear manifold. These methods first compute an eigenvalue decomposition of the sample covariance matrix. Next, they evaluate a pseudo-spectrum over many range-angle candidates. The cost of both steps grows with the array size and the grid resolution.

Quantum phase estimation (QPE) estimates the eigenphases of a unitary operator on a phase register, given efficient controlled applications of the operator and an input eigenstate \cite{Nielsen2010QCQI}. QPE isolates a given eigenvalue only when the system register holds the corresponding eigenstate, or a state closely prepared to its original \cite{Abrams1999Eigen}. Therefore, quantum spectrum estimators need prior eigen-information about the matrix under study. Existing works either assume that an oracle supplies the eigenstates \cite{Laskar2023TQE} or learn the spectrum in a preliminary stage. Quantum MUSIC for far-field direction finding uses quantum principal component analysis (qPCA) \cite{Lloyd2014QPCA} to sample the principal eigenvalues \cite{meng2020quantum}, or a variational eigensolver to learn the eigenbasis \cite{Meng2022HybridMIMO}. The eigenstates of a measured sample covariance matrix are unknown, and obtaining them is a central bottleneck of QPE-based subspace methods. Quantum-assisted studies addressed covariance-spectrum processing and detection in far-field and radar-communication settings \cite{laskar2022eigentcom,Naskar2026QRadCom}. Quantum subspace methods for the near-field joint estimation of range and angle are under-explored, in particular in the case of quantum subspace projection with no prior eigen-information. This work also quantifies how finite phase resolution and a finite number of quantum measurements affect the localization error. Table~\ref{tab:literature} summarizes the existing methods in relation to these considerations.

MUSIC locates the sources at the minima of the projection of the steering vector onto the noise subspace of the sample covariance matrix $\Rhat$ \cite{Schmidt1986MUSIC}. Equivalently, for a normalized steering state $\ket{a(r,\theta)}$ of a candidate location at range $r$ and angle $\theta$, the sources lie at the maxima of $\bra{a(r,\theta)}\Ps\ket{a(r,\theta)}$, where $\Ps$ is the projector onto the signal subspace of $\Rhat$. This work shows that QPE evaluates this quantity directly from the steering state, without availability of the eigenvectors of $\Rhat$. We refer to the proposed method as Q-SPARSE: Quantum Subspace Projection for Angle-Range Spectrum Estimation.

The main contributions of this paper are as follows.
\begin{enumerate}
\item {Quantum subspace projection:} We formulate near-field joint range--angle estimation as a quantum spectral projection based on \(\bra{a(r,\theta)}h(\Rhat)\ket{a(r,\theta)}\), where \(h(\cdot)\) is a spectral filter. The array steering vector, determined by the array geometry, is encoded as a quantum state and used as the input to quantum phase estimation (QPE). A filter applied to the phase register accumulates the weights associated with the signal eigenvalues. This avoids the preparation cost of the eigenvectors of $\Rhat$ required as input to conventional QPE algorithms.

\item {Two estimators and model-order estimation:} We propose hard-spectral Q-SPARSE (\HS{}, Algorithm~\ref{alg:hard}), which thresholds the phase register at the Marchenko--Pastur edge and has the same maximizer as MUSIC under spectral separation. We also propose soft-spectral Q-SPARSE (\SSQ{}, Algorithm~\ref{alg:soft}), which replaces the hard threshold with a logistic filter. The same quantum architecture, with a maximally mixed input, can be used to estimate the number of sources.

\item {Finite-precision characterization:} Using the exact QPE kernel and a guard-banded phase mapping, we derive the pseudo-spectrum obtained with \(q\) phase qubits. We also derive the distribution of the noise-only pseudo-spectrum and use it to calibrate the detection threshold (Lemma~\ref{lem:null}). A leakage bound shows that the required number of phase qubits is determined by the spectral dynamic range of \(\Rhat\) (Lemma~\ref{lem:leakage}).

\item {Statistical model and shot requirement:} We derive the joint distribution linking the received snapshots to the measured ancilla counts. We decompose the pseudo-spectrum error into shot-noise, leakage, filter-bias, and finite-snapshot components. We then derive the number of shots required to preserve the spectral peaks with a prescribed probability (Theorem~\ref{thm:peak}).

\item {Fundamental estimation limits:} We show that the quantum Fisher information (QFI) of the classical-quantum state produced by Q-SPARSE equals the Fisher information of the received snapshots (Theorem~\ref{thm:conservation}). Therefore, the stochastic Cram\'er--Rao bound (CRB) remains a lower bound on the error covariance of locally unbiased estimators based on measurements of the quantum registers. For a single source, we derive a finite-shot quantum Cram\'er--Rao bound (QCRB) that exceeds the CRB by an explicit factor converging to one as the number of shots increases (Theorem~\ref{thm:finite_shot}). These results establish that quantum processing does not improve the statistical information available in the snapshots; any advantage of Q-SPARSE must arise from its computational cost.

\item {Computational complexity:} We characterize the cost of each processing step, including data loading and state preparation, in terms of the numbers of antennas, snapshots, and sources, the grid size, the signal-to-noise ratio (SNR), and the source precision. The analysis identifies the conditions under which the quantum cost is lower than that of NF-MUSIC. We do not claim an unconditional quantum speedup.

\item {Numerical and hardware validation:} We compare both estimators with NF-MUSIC using the exact spherical-wave model in the data generation, estimators, and performance bounds. We also execute the Q-SPARSE circuits on an IBM quantum processor and compare the hardware results with noiseless simulations of the same circuits to assess the robustness of the algorithms on real hardware.
\end{enumerate}

The soft-threshold estimator and the finite-\(q\) pseudo-spectrum were introduced in \cite{Laskar2026QSPARSEconf}; the hard-threshold estimator, items~3--6, and the hardware experiment are new. Sections~\ref{sec:model}--\ref{sec:conclusion} present the system model, the algorithms, the analysis, the results, and the conclusions. The proofs of the theorems, additional results, and hardware details are given in the supplementary material.

{Notation:} Boldface lowercase and uppercase letters denote vectors and matrices, respectively; $(\cdot)^{\mathsf T}$ and $(\cdot)^{H}$ denote the transpose and the conjugate transpose. For a unit vector $\bm a$, $\ket{a}$ denotes the state with amplitudes $[\bm a]_n$, and $\braket{a}{b}=\bm a^H\bm b$. $\norm{\cdot}_2$ is the spectral norm (the Euclidean norm for vectors), and $\bm A\succeq\bm B$ means that $\bm A-\bm B$ is positive semidefinite. $\bm I_N$ is the $N\times N$ identity matrix, $\Tr(\cdot)$ the trace, $\mathrm{Re}(\cdot)$ the real part, $\norm{\cdot}_F$ the Frobenius norm, $\E[\cdot]$ the expectation, and $\ii=\sqrt{-1}$. $\CN(\bm 0,\bm R)$ and $\mathrm{Bin}(M,p)$ denote the circularly symmetric complex Gaussian and the binomial distributions, respectively; i.i.d.\ stands for independent and identically distributed, $\bm 1\{\cdot\}$ is the indicator function, $\lceil\cdot\rceil$ the ceiling function, and $\Oh$ and $\tOh$ are the standard order notations, the latter suppressing poly-logarithmic factors.

\begin{table*}[ht!]
\centering
\caption{Comparison with related work. Eigen-information: spectral information of the covariance matrix that a method needs before its spectral projection. Simulator: classical simulation of the quantum circuits. Hardware: execution on a quantum processor. ``--'': not specified in the cited work.}
\label{tab:literature}
\renewcommand{\arraystretch}{1.0}
\footnotesize
\setlength{\tabcolsep}{3pt}
\begin{tabular}{@{}p{0.10\linewidth} p{0.11\linewidth} p{0.12\linewidth} p{0.24\linewidth} p{0.26\linewidth} p{0.11\linewidth}@{}}
\toprule
Work & Wavefront & Parameters & Processing & Eigen-information & Hardware \\
\midrule
\multicolumn{6}{@{}l}{\textit{Classical subspace methods}}\\
\cmidrule(r){1-6}
\cite{Schmidt1986MUSIC} & Plane wave & Angle & Noise-subspace search & Not applicable & Not applicable\\
\cite{Huang1991NearField} & Spherical wave & Angle and range & Near-field subspace search & Not applicable & Not applicable\\
\cite{Cui2022Polar,Daei2025ISAC,daei2026living} & Spherical wave & Angle and range & Polar-domain, lifted, and off-grid estimation & Not applicable & Not applicable\\
\midrule
\multicolumn{6}{@{}l}{\textit{Quantum subspace methods}}\\
\cmidrule(r){1-6}
\cite{Laskar2023TQE} & -- & -- & QPE on Toeplitz-structured matrices & Known eigenstates (oracle) & Simulator\\
\cite{laskar2022eigentcom,Naskar2026QRadCom} & -- & -- & Eigenvalue-spectrum processing & Known eigenstates (oracle)& Simulator\\
\cite{meng2020quantum} & Plane wave & Angle & qPCA-based MUSIC & Learned eigenvalues (qPCA stage) & Not implemented\\
\cite{Meng2022HybridMIMO} & Plane wave & Angle & Variational MUSIC for hybrid MIMO & Learned eigenbasis (variational circuit) & Simulator\\
This work & Spherical wave & Angle and range & QPE on the steering state with a spectral filter & None (no eigenstates, no learning stage) & QPU ($N=8$, azimuth)\\
\bottomrule
\end{tabular}
\end{table*}

\section{System Model}
\label{sec:model}
\subsection{Near-Field Array Geometry}
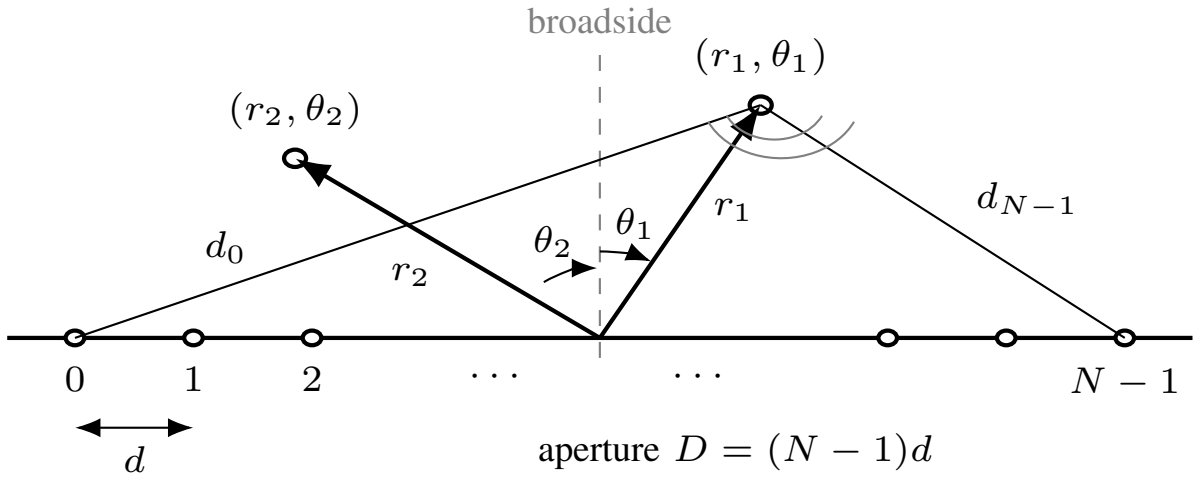
\begin{figure}[ht!]
\centering
\begin{tikzpicture}[x=0.56cm,y=0.44cm,>=Latex,font=\scriptsize]
  \draw[thick] (-7.0,0) -- (7.0,0);
  \draw[dashed,gray] (0,-0.3) -- (0,4.3);
  \node[gray,above] at (0,4.3) {broadside};
  \foreach \x/\lab in {-6.2/{0},-4.8/{1},-3.4/{2},3.4/{},4.8/{},6.2/{N-1}}{
    \filldraw[fill=white,thick] (\x,0) circle (0.11);
    \node[below=2pt] at (\x,0) {$\lab$};}
  \node[below=2pt] at (-1.2,0) {$\cdots$};
  \node[below=2pt] at (1.2,0) {$\cdots$};
  \draw[<->] (-6.2,-1.35) -- (-4.8,-1.35);
  \node[below=0pt] at (-5.5,-1.35) {$d$};
  \node[below=0pt] at (1.6,-1.15) {aperture $D=(N-1)d$};
  \coordinate (T1) at (1.9,3.5);
  \coordinate (T2) at (-3.6,2.7);
  \filldraw[fill=white,thick] (T1) circle (0.13);
  \filldraw[fill=white,thick] (T2) circle (0.13);
  \node[above=2pt] at (T1) {$(r_1,\theta_1)$};
  \node[above=2pt] at (T2) {$(r_2,\theta_2)$};
  \draw[->,thick] (0,0) -- (T1) node[pos=0.55,right=1pt] {$r_1$};
  \draw[->,thick] (0,0) -- (T2) node[pos=0.5,below left=-1pt] {$r_2$};
  \draw[->] (0,1.3) arc[start angle=90,end angle=62,radius=1.3];
  \node at (0.42,1.72) {$\theta_1$};
  \draw[<-] (-0.03,1.05) arc[start angle=90,end angle=127,radius=1.05];
  \node at (-0.55,1.45) {$\theta_2$};
  \draw[thin] (-6.2,0) -- (T1) node[pos=0.22,above=1pt] {$d_0$};
  \draw[thin] (6.2,0) -- (T1) node[pos=0.45,above right=-1pt] {$d_{N-1}$};
  \draw[gray] ($(T1)+(-0.40,-0.16)$) arc[start angle=205,end angle=335,radius=0.62];
  \draw[gray] ($(T1)+(-0.62,-0.25)$) arc[start angle=205,end angle=335,radius=0.95];
\end{tikzpicture}
\caption{Near-field ULA geometry and element indexing. The distances $d_n(r,\theta)$ (shown for source~1) are nonlinear functions of the element position $x_n$, and the resulting wavefront curvature (gray arcs) depends jointly on range and angle.}
\label{fig:geometry}
\end{figure}

Consider a uniform linear array (ULA) of $N$ elements with spacing $d$ and aperture $D=(N-1)d$, centered at the origin, with element positions $x_n=(n-\frac{N-1}{2})d$, $n=0,\ldots,N-1$. A source at range $r>0$ and angle $\theta\in(-\pi/2,\pi/2)$ measured from the array broadside (Fig.~\ref{fig:geometry}) is located at a distance
\begin{align}
d_n(r,\theta)=\sqrt{r^2+x_n^2-2rx_n\sin\theta}
\label{eq:exact_distance}
\end{align}
from the $n$th element.

Let $\lambda_c$ be the wavelength at the carrier frequency $f_c$ and $k_c=2\pi/\lambda_c$ the wavenumber. After removing the array-center phase, the spherical-wave steering vector, normalized to unit norm, is
\begin{align}
[\aNF(r,\theta)]_n=\frac{1}{\sqrt{N}}\exp\left[-\ii k_c\psi_n(r,\theta)\right],\qquad \psi_n=d_n-r.
\label{eq:steering}
\end{align}
For $|x_n|/r\ll1$, the Fresnel approximation yields
\begin{align}
\psi_n=-x_n\sin\theta+\frac{x_n^2\cos^2\theta}{2r}+\Oh\left(\frac{|x_n|^3}{r^2}\right).
\label{eq:fresnel_expansion}
\end{align}
The first term is the plane-wave phase and the second is the curvature term. With $u=\sin\theta$ and $v=1/r$, the Fresnel phase is linear in $u$ and, for a fixed $u$, linear in $v$. We use \eqref{eq:exact_distance}--\eqref{eq:steering} in all computations and \eqref{eq:fresnel_expansion} only to state scaling laws. The Rayleigh distance $r_{\rm R}=2D^2/\lambda_c$ serves as the reference for the near-field/far-field transition \cite{Daei2025Boundary}.

\subsection{Snapshot Model}
Consider $K$ uncorrelated narrowband sources at $(r_k,\theta_k)$, and let $\bm A=[\aNF(r_1,\theta_1),\ldots,\aNF(r_K,\theta_K)]$. The $L$ received snapshots are $\bm y_\ell=\bm A\bm s_\ell+\bm n_\ell$, $\ell=1,\ldots,L$, where $\bm s_\ell\in\mathbb C^K$ contains the source signals with covariance $\bm R_s=\E[\bm s_\ell\bm s_\ell^H]$ and $\bm n_\ell\sim\CN(\bm 0,\sigma_n^2\bm I_N)$ is the additive noise with variance $\sigma_n^2$. The population and sample covariance matrices are
\begin{align}
\bm R_y=\bm A\bm R_s\bm A^H+\sigma_n^2\bm I_N,\qquad
\Rhat=\frac{1}{L}\bm Y\bm Y^H,
\label{eq:sample_cov}
\end{align}
with $\bm Y=[\bm y_1,\ldots,\bm y_L]\in\mathbb C^{N\times L}$, and the aggregate per-antenna SNR is $\snr=\Tr(\bm A\bm R_s\bm A^H)/(N\sigma_n^2)$. Because $\norm{\aNF}_2=1$, the $K$ nonzero eigenvalues of $\bm A\bm R_s\bm A^H$ sum to $N\snr\sigma_n^2$; for a single source, $s=N\snr$ is the ratio of this eigenvalue to the noise variance $\sigma_n^2$.

\subsection{Signal-Subspace Form of Near-Field MUSIC}
\label{subsec:criterion}
For analysis purposes only, consider the eigenvalue decomposition (EVD) $\Rhat=\sum_{i=1}^{N}\lambda_i\ket{u_i}\bra{u_i}$ with sample eigenvalues $\lambda_1\ge\cdots\ge\lambda_N\ge0$ and eigenvectors $\ket{u_i}$, and let $\Ps=\sum_{i=1}^{K}\ket{u_i}\bra{u_i}$ and $\Pn=\bm I-\Ps$ denote the signal and noise projectors. With $\ket{a}=\ket{a(r,\theta)}$ the state of $\aNF(r,\theta)$, MUSIC evaluates the pseudo-spectrum $P_{\rm MUSIC}=1/\bra{a}\Pn\ket{a}=1/(1-\bra{a}\Ps\ket{a})$, so that the normalized MUSIC search seeks the maxima of
\begin{align}
S_{\rm s}(r,\theta)=\bra{a(r,\theta)}\Ps\ket{a(r,\theta)}=\sum_{i=1}^{K}|\braket{u_i}{a(r,\theta)}|^2 .
\label{eq:sscore}
\end{align}
The objective of Q-SPARSE is to evaluate \eqref{eq:sscore} without access to the eigenvectors $\ket{u_i}$. Its ideal hard-threshold form coincides with normalized MUSIC (Section~\ref{subsec:hard}); differences arise from finite precision, finite shots, thresholding, or a modified spectral weighting.

\section{The Q-SPARSE Algorithms}
\label{sec:qsparse}

Q-SPARSE evaluates a polar grid $\mathcal G$ of $G$ candidate locations $g=(r,\theta)$. QPE employs $q$ phase qubits, which resolve $Q=2^q$ phase bins. Let $\alpha_0\ge\norm{\Rhat}_2$ be a spectral scaling parameter and $\nu\in(0,\tfrac14)$ a guard-band fraction, and define
\begin{align}
\alpha=\frac{\alpha_0}{1-2\nu},\quad \mu=\nu\alpha,\quad
\bm U_R=\exp\!\left[\ii2\pi\frac{\Rhat+\mu\bm I}{\alpha}\right],
\label{eq:UR}
\end{align}
so that $\bm U_R\ket{u_i}=e^{\ii2\pi\phi_i}\ket{u_i}$ with $\phi_i=(\lambda_i+\mu)/\alpha\in[\nu,1-\nu]$. QPE outcomes are defined modulo one (i.e., on a circle): without a guard band ($\nu=0$), the noise eigenvalues lie next to the wrap-around point and leak into the highest bins, which a signal-selecting filter weights by one. With the guard band, both ends of the spectrum are $\nu Q$ bins away from the wrap-around point. The choice $\alpha_0=\Tr(\Rhat)$ is always valid; alternatively, $\alpha_0=\chi\lambda_1$, with a margin $\chi>1$ and $\lambda_1$ estimated by a few power iterations on $\bm Y$, reduces the required phase resolution by the factor $\Tr(\Rhat)/\lambda_1$. Each candidate location is encoded as the steering state $\ket{a(r,\theta)}=\sum_na_n(r,\theta)\ket{n}$ on $n_s=\log_2N$ qubits (we take $N=2^{n_s}$; otherwise, the state is zero-padded to $2^{\lceil\log_2N\rceil}$ amplitudes), and in the (unknown) eigenbasis it is expressed as $\ket{a(r,\theta)}=\sum_{i}c_i(r,\theta)\ket{u_i}$ with $c_i=\braket{u_i}{a(r,\theta)}$.

\subsection{QPE on the Steering State}
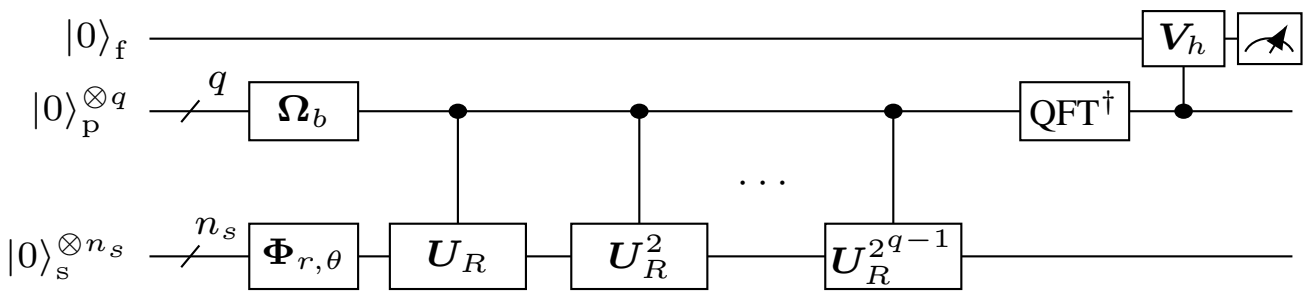
\begin{figure}[ht!]
\centering
\begin{tikzpicture}[x=0.60cm,y=0.48cm,font=\scriptsize,>=Latex]
  \draw (0,3) node[left] {$\ket{0}_{\rm f}$} -- (12.6,3);
  \draw (0,2) node[left] {$\ket{0}^{\otimes q}_{\rm p}$} -- (12.6,2);
  \draw (0,0) node[left] {$\ket{0}^{\otimes n_s}_{\rm s}$} -- (12.6,0);
  \draw (0.35,1.85) -- (0.55,2.15); \node at (0.75,2.38) {$q$};
  \draw (0.35,-0.15) -- (0.55,0.15); \node at (0.75,0.38) {$n_s$};
  \draw[fill=white] (1.1,1.6) rectangle (2.3,2.4); \node at (1.7,2) {$\bm\Omega_b$};
  \draw[fill=white] (1.1,-0.45) rectangle (2.3,0.45); \node at (1.7,0) {$\bm\Phi_{r,\theta}$};
  \foreach \x/\lab in {3.4/{\bm U_R},5.4/{\bm U_R^{2}},8.2/{\bm U_R^{2^{q-1}}}}{
    \draw[fill=black] (\x,2) circle (0.09);
    \draw (\x,2) -- (\x,0.45);
    \draw[fill=white] (\x-0.75,-0.45) rectangle (\x+0.75,0.45); \node at (\x,0) {$\lab$};}
  \node at (6.8,1.0) {$\cdots$};
  \draw[fill=white] (9.6,1.6) rectangle (10.8,2.4); \node at (10.2,2) {QFT$^\dagger$};
  \draw[fill=black] (11.4,2) circle (0.09);
  \draw (11.4,2) -- (11.4,2.62);
  \draw[fill=white] (10.95,2.62) rectangle (11.85,3.38); \node at (11.4,3) {$\bm V_h$};
  \draw[fill=white] (12.0,2.65) rectangle (12.7,3.35);
  \draw (12.08,2.82) arc[start angle=160,end angle=20,radius=0.28];
  \draw[->] (12.35,2.8) -- (12.55,3.2);
\end{tikzpicture}
\caption{Q-SPARSE circuit for one candidate location. $\bm\Omega_b$ prepares the phase-register input window of Section~\ref{subsec:finiteq} (Hadamard gates $\bm H^{\otimes q}$ or a tapered window), $\bm\Phi_{r,\theta}$ prepares the steering state, phase qubit $j$ controls $\bm U_R^{2^j}$, and $\bm V_h$ writes the filter value onto the ancilla qubit (comparator for \HS, outcome-controlled rotation for \SSQ).}
\label{fig:circuit}
\end{figure}

The circuit comprises a phase register (p) of $q$ qubits, a system register (s) of $n_s$ qubits, and an ancilla qubit (f). QPE, composed of controlled powers of $\bm U_R$ followed by the inverse quantum Fourier transform (QFT$^\dagger$), maps $\sum_ic_i\ket{u_i}$ to $\sum_{i}c_i|\tilde\phi_i\rangle_{\rm p}|u_i\rangle_{\rm s}$, where $\tilde\phi_i$ is a $q$-bit estimate of $\phi_i$, up to finite-resolution leakage. The phase register thus resolves the spectral components of the candidate state: since QPE acts linearly, the outcome of $\lambda_i$ occurs with probability $|c_i|^2$, up to the kernel of Section~\ref{subsec:finiteq}. Conventional QPE estimators need an eigenstate at the input to isolate one eigenvalue \cite{Abrams1999Eigen,Laskar2023TQE}; Q-SPARSE needs only the weight of a spectral region, which a filter on the phase register provides. Bin $m$ corresponds to the eigenvalue $\bar\lambda_m$,
\begin{align}
\bar\lambda_m=\alpha\frac{m}{Q}-\mu,\qquad m=0,\ldots,Q-1.
\label{eq:lambda_bin}
\end{align}
Fig.~\ref{fig:circuit} shows the circuit; the system register is initialized in the steering state, not in an eigenstate of $\bm U_R$. 

\subsection{HS-QSPARSE: Hard-Threshold Spectral Filter}
\label{subsec:hard}
Let $h_{\rm H}(\lambda)=\bm 1\{\lambda\ge\lambda_{\rm th}\}$ denote the hard-threshold filter with threshold $\lambda_{\rm th}$. A reversible comparator writes the filter output onto the ancilla qubit, $|m\rangle_{\rm p}|0\rangle_{\rm f}\mapsto|m\rangle_{\rm p}|h_{\rm H}(\bar\lambda_m)\rangle_{\rm f}$. With exact QPE and $\lambda_{K+1}<\lambda_{\rm th}\le\lambda_K$, the probability of measuring the ancilla qubit in state $\ket{1}$ is
\begin{align}
p_{\rm H}(r,\theta)=\sum_{i=1}^{K}|c_i(r,\theta)|^2=\bra{a(r,\theta)}\Ps\ket{a(r,\theta)},
\label{eq:hard_ideal_score}
\end{align}
so that $P_{\rm MUSIC}=1/(1-p_{\rm H})$, and the two functions share the same maximizers. We set the threshold to the upper Marchenko--Pastur edge, $\lambda_{\rm th}=\lambda_+$, defined in \eqref{eq:mp_edge}.

\begin{algorithm}[t]
\caption{HS-QSPARSE (hard-threshold spectral filter)}
\label{alg:hard}
\begin{algorithmic}[1]
\small
\Require $\bm Y$ (or access model A1); grid $\mathcal G$; $\lambda_{\rm th}=\lambda_+$; $q$; guard $\nu$; shots $M$, $M_K$; levels $\rho_{\rm nms}$, $\rho_{\rm fit}$ (Section~\ref{subsec:order}); false-alarm probability $P_{\rm FA}$.
\Ensure $\{(\widehat r_k,\widehat\theta_k)\}_{k=1}^{\widehat K}$.
\State $\alpha_0\gets\Tr(\Rhat)$ or $\chi\lambda_1$; $\alpha\gets\alpha_0/(1-2\nu)$; $\mu\gets\nu\alpha$; $m_{\rm th}\gets\lceil Q(\lambda_{\rm th}+\mu)/\alpha\rceil$.
\State {Model-order estimation:} run $M_K$ shots with a uniformly random basis state $\ket{n}$, $n<N$, on the system register and ancilla $\bm 1\{m\ge m_{\rm th}\}$; $\widehat p_{\rm mix}\gets$ empirical frequency of ancilla outcome~1; $\widehat K\gets\operatorname{round}(N\widehat p_{\rm mix})$ \eqref{eq:model_order}.
\ForAll{$g=(r,\theta)\in\mathcal G$}
    \State Prepare $\bm H^{\otimes q}$ on the phase register and $\ket{a(r,\theta)}$ on the system register.
    \State Apply $\bm U_R^{2^j}$ controlled by qubit $j$, $j<q$; apply QFT$^\dagger$.
    \State Comparator: ancilla $\gets\bm 1\{m\ge m_{\rm th}\}$; measure the ancilla.
    \State $\widehat S_{\rm H}(g)\gets$ empirical frequency of ancilla outcome~1 over $M$ shots.
\EndFor
\State $\gamma\gets(1-P_{\rm FA})$-quantile of $\max_g\widehat S_{\rm H}$ on noise-only data.
\State Declare up to $\widehat K$ peaks of $\widehat S_{\rm H}$ above $\gamma$ by successive non-maximum suppression \eqref{eq:nms}.
\State Refine each peak by a quadratic fit in $(\sin\theta,1/r)$ over the grid cells with coherence $\ge\rho_{\rm fit}$.
\end{algorithmic}
\end{algorithm}

In Algorithm~\ref{alg:hard}, $M$ and $M_K$ are the numbers of shots per candidate location and for the model-order estimator (Section~\ref{subsec:order}), $m$ is the phase-register outcome, and $\gamma$ is the peak-detection threshold. Lines~3--8 produce one Bernoulli sample per shot, with a comparator of $\Oh(q)$ gates; lines~9--11 post-process the $G$ pseudo-spectrum values classically. The hard-threshold filter is exact only if no sample eigenvalue lies within a few bins of $\lambda_{\rm th}$ (Lemma~\ref{lem:leakage}).

\subsection{SS-QSPARSE: Soft-Threshold Spectral Filter}
A hard partition of the spectrum becomes unstable when sample eigenvalues cluster near the edge. The logistic filter
\begin{align}
h_{\rm S}(\lambda)=\left[1+\exp\left(-\frac{\lambda-\lambda_+}{w}\right)\right]^{-1},\qquad w=\beta\lambda_+,
\label{eq:soft_filter}
\end{align}
with width parameter $\beta>0$, yields the matrix-function pseudo-spectrum
\begin{align}
S_{h}(r,\theta)&=\bra{a(r,\theta)}h(\Rhat)\ket{a(r,\theta)}\nonumber\\
&=\sum_{i=1}^{N}h(\lambda_i)|c_i(r,\theta)|^2
\label{eq:soft_ideal}
\end{align}
with $h=h_{\rm S}$. It is a positive spectral filter, not a projector, and it has a classical counterpart; any accuracy difference it produces stems from spectral regularization. In the coherent implementation, a rotation controlled by the phase-register outcome, $\ket{m}_{\rm p}\ket{0}_{\rm f}\mapsto\ket{m}_{\rm p}(\sqrt{1-h_m}\ket{0}+\sqrt{h_m}\ket{1})_{\rm f}$ with $h_m=h_{\rm S}(\bar\lambda_m)$, is applied using $\operatorname{poly}(q)$ gates; in the sampled implementation, the phase register is measured and the outcome $m$ is weighted by $h_m$ classically. Both have the same expectation, and the coherent form is required only inside quantum amplitude estimation \cite{Brassard2002AE}.

\begin{algorithm}[t]
\caption{SS-QSPARSE (soft-threshold spectral filter)}
\label{alg:soft}
\begin{algorithmic}[1]
\small
\Require As in Algorithm~\ref{alg:hard}, plus $\beta$.
\Ensure $\{(\widehat r_k,\widehat\theta_k)\}_{k=1}^{\widehat K}$.
\State Phase mapping as in Algorithm~\ref{alg:hard}; $w\gets\beta\lambda_+$; $h_m\gets h_{\rm S}(\alpha m/Q-\mu)$, $m<Q$.
\State {Model-order estimation:} as in line~2 of Algorithm~\ref{alg:hard}, with the filter-encoding operation of line~5 of this algorithm.
\ForAll{$g=(r,\theta)\in\mathcal G$}
    \State Prepare $\bm H^{\otimes q}$ and $\ket{a(r,\theta)}$; apply the controlled powers and QFT$^\dagger$.
    \State Coherent: rotate the ancilla by $h_m$ and measure it. Sampled: measure $m$ and record $h_m$.
    \State $\widehat S_{\rm S}(g)\gets$ sample mean of the ancilla-qubit outcomes (or of $h_m$) over $M$ shots.
\EndFor
\State $\gamma\gets(1-P_{\rm FA})$-quantile of $\max_g\widehat S_{\rm S}$ on noise-only data.
\State Declare up to $\widehat K$ peaks above $\gamma$ by \eqref{eq:nms}; refine as in Algorithm~\ref{alg:hard}.
\end{algorithmic}
\end{algorithm}

Relative to Algorithm~\ref{alg:hard}, only the filter-encoding operation $\bm V_h$ of Fig.~\ref{fig:circuit} changes in Algorithm~\ref{alg:soft}. The leakage of the soft filter is governed by the dynamic range $\alpha/w$, independently of the eigengap at the edge (Lemma~\ref{lem:leakage}), so eigenvalues near $\lambda_+$ are tolerated. In exchange, the noise eigenvalues receive nonzero weight, which raises the pseudo-spectrum by a common-mode offset \eqref{eq:affine} that is reflected in $\gamma$.

\subsection{\texorpdfstring{Finite-$q$ Pseudo-Spectrum}{Finite-q Pseudo-Spectrum}}
\label{subsec:finiteq}
Let the phase register be initialized in the state $\sum_{\ell=0}^{Q-1}b_\ell\ket{\ell}$ with window coefficients $b_\ell$, $\sum_\ell|b_\ell|^2=1$; standard QPE uses the rectangular window $b_\ell=Q^{-1/2}$. For a single eigenphase $\phi$, the controlled powers and the inverse QFT yield the outcome $m$ with probability
\begin{align}
\kappa_q(m\mid\phi)=\left|\frac{1}{\sqrt Q}\sum_{\ell=0}^{Q-1}b_\ell\,e^{\ii2\pi\ell(\phi-m/Q)}\right|^2 .
\label{eq:qpe_kernel_sum}
\end{align}
For the rectangular window, $\kappa_q(m\mid\phi)=\sin^2(\pi Q\vartheta)/[Q^2\sin^2(\pi\vartheta)]$ with $\vartheta=\phi-m/Q$. With the circular bin distance $d_m=Q\min_{z\in\mathbb Z}|\vartheta-z|$, the inequality $|\sin(\pi\vartheta)|\ge2|\vartheta-z|$ yields
\begin{align}
\kappa_q(m\mid\phi)\le\frac{1}{4d_m^2}.
\label{eq:kernel_tail}
\end{align}
The outcome distribution of the phase register for a candidate location is the mixture $p_m(r,\theta)=\sum_{i}|c_i(r,\theta)|^2\kappa_q(m\mid\phi_i)$, so that for $h\in\{h_{\rm H},h_{\rm S}\}$ the probability of ancilla outcome~1 is
\begin{align}
S^{(q)}(r,\theta)=\sum_{i=1}^{N}\widetilde h_i|c_i(r,\theta)|^2,\quad
\widetilde h_i=\sum_{m=0}^{Q-1}h(\bar\lambda_m)\kappa_q(m\mid\phi_i).
\label{eq:finite_score}
\end{align}
Finite-precision QPE does not simply round each eigenvalue; instead, it replaces $h(\lambda_i)$ by the kernel-averaged weight $\widetilde h_i$. The $d^{-2}$ tail decay is specific to the rectangular window; tapered windows trade a wider main lobe for faster-decaying tails.

\subsection{Model-Order Estimation and Peak Extraction}
\label{subsec:order}
With the system register in the maximally mixed state (a uniformly random $\ket{n}$, $n<N$, per shot), the probability of ancilla outcome~1 is
\begin{align}
p_{\rm mix}=\frac{1}{N}\sum_{i=1}^N\widetilde h_i\;\approx\;\frac{1}{N}\Tr\big[h(\Rhat)\big],
\label{eq:model_order}
\end{align}
which, for $h_{\rm H}$, counts the eigenvalues above $\lambda_{\rm th}$ (after scaling by $N$), so that $\widehat K=\operatorname{round}(N\widehat p_{\rm mix})$, where $\widehat p_{\rm mix}$ is the empirical frequency of ancilla outcome~1 over $M_K$ shots. With $h_{\rm S}$, $p_{\rm mix}$ also accumulates the nonzero weights $h_{\rm S}(\lambda_i)>0$ of the noise eigenvalues, so that $\widehat K\ge K$ in general, and the threshold $\gamma$ determines which of the $\widehat K$ candidate peaks are declared. Let $\widehat S(g)$ denote the estimated pseudo-spectrum ($\widehat S_{\rm H}$ or $\widehat S_{\rm S}$). The ambiguity function $|\braket{a(g)}{a(g')}|^2$ decays rapidly in angle and slowly in range; hence, after accepting $g_1=\arg\max_g\widehat S(g)$, we remove all grid points $g$ satisfying
\begin{align}
|\braket{a(g)}{a(g_1)}|^2\ge\rho_{\rm nms}
\label{eq:nms}
\end{align}
before searching for the next maximum, where $\rho_{\rm nms}$ is the suppression level. Each accepted peak is refined by a least-squares quadratic fit in $(u,v)$ over the grid cells whose coherence with the peak exceeds $\rho_{\rm fit}$; the fit pools the measurement outcomes of many grid points, which is important in the presence of shot noise (Section~\ref{subsec:shots}).

\subsection{Implementation Without Explicit Eigenvectors}
\label{subsec:implementation}
A classical simulator may evaluate \eqref{eq:finite_score} with an eigensolver; this computes the outcome distribution of the circuit and is not part of the algorithm. The steering state has equal-magnitude amplitudes and deterministic phases. After a Hadamard layer, the Fresnel phase \eqref{eq:fresnel_expansion}, which is a quadratic polynomial in the index $n=\sum_j2^jn_j$ with binary digits $n_j$, is applied exactly using $n_s$ single-qubit gates and $n_s(n_s-1)/2$ controlled-phase gates. The state-preparation cost is therefore $C_A=\Oh(\log^2N)$ gates, provided that the neglected cubic phase, bounded by $k_cD^3/(16r^2)$, is small. At the shortest ranges of Section~\ref{sec:results}, this bound reaches $0.20$~rad ($N=64$, $r=2.65$~m) and $0.84$~rad ($N=16$, $r=0.15$~m); there, the exact phase \eqref{eq:exact_distance} is required, which uses reversible arithmetic circuits of size $\operatorname{poly}(n_s)$.

\textit{Assumption A1 (snapshot access).} A unitary $\bm O_Y$ of cost $C_Y$ prepares the state $\ket{Y}=\norm{\bm Y}_F^{-1}\sum_{n,\ell}y_{n\ell}\ket{n}_{\rm s}\ket{\ell}_{\rm e}$, where $y_{n\ell}$ are the entries of $\bm Y$ and (e) is an auxiliary snapshot register. A quantum random access memory \cite{Giovannetti2008QRAM} with a tree-structured data structure \cite{Kerenidis2017Recommendation} achieves $C_Y=\operatorname{polylog}(NL)$ after a classical preprocessing pass of $\tOh(NL)$. The reduced state on the system register is $\Tr_{\rm e}\ket{Y}\bra{Y}=\bm Y\bm Y^H/\norm{\bm Y}_F^2=\Rhat/\Tr(\Rhat)$, so that two calls to $\bm O_Y$ suffice to block-encode $\Rhat/\Tr(\Rhat)$ \cite{Low2019Qubitization,Gilyen2019QSVT}, and $\Rhat$ is never formed explicitly. With $\alpha_0=\Tr(\Rhat)$, the power $\bm U_R^{2^j}$ corresponds to a Hamiltonian simulation \cite{Berry2015Hamiltonian,Laskar2024ECG} for time $2\pi(1-2\nu)2^j$, which can be implemented to accuracy $\epsilon_{\rm sim}$ with $\Oh(2^j+\log(1/\epsilon_{\rm sim}))$ queries via qubitization \cite{Low2019Qubitization}.

\section{Error and Complexity Analysis}
\label{sec:analysis}
Our results rely on four assumptions: (i) the array geometry and the steering model \eqref{eq:steering} are known (mutual coupling, gain and phase errors, and multipath are not modeled; the ideal \HS{} inherits the sensitivity of MUSIC to them through \eqref{eq:hard_ideal_score}); (ii) the sources are uncorrelated and narrowband; (iii) the noise is spatially white with known variance $\sigma_n^2$; and (iv) controlled access to $e^{\ii t\Rhat}$ is available, and its cost enters every complexity statement. The existence of a $K$-dimensional sample signal subspace with a nonempty orthogonal complement requires
\begin{align}
K<\min(N,L),
\label{eq:identifiability}
\end{align}
which is an identifiability condition imposed by the array and the data: additional phase qubits cannot recover spatial degrees of freedom or sample rank that the data do not contain. The reference threshold of both spectral filters is the upper Marchenko--Pastur edge \cite{Marchenko1967}
\begin{align}
\lambda_+=\sigma_n^2\left(1+\sqrt{N/L}\right)^2 ,
\label{eq:mp_edge}
\end{align}
which is the limit of the largest noise eigenvalue as $N,L\to\infty$ with $N/L\to\tau$. For a single source and $\tau=N/L$, the largest sample eigenvalue separates from the noise bulk only if $s=N\snr>\sqrt\tau$ \cite{Baik2005BBP}, in which case
\begin{align}
\frac{\lambda_1}{\sigma_n^2}\to(1+s)\Big(1+\frac \tau s\Big),\qquad
|\braket{u_1}{a}|^2\to\frac{1-\tau/s^2}{1+\tau/s}
\label{eq:spiked}
\end{align}
\cite{Baik2005BBP,Paul2007}. The limit of $\lambda_1$ exceeds $\lambda_+$ if and only if $s>\sqrt\tau$; hence, the edge-based rule retains a source precisely when it is detectable. Since $\lambda_+$ is an asymptotic reference and not a finite-sample guarantee, the peak threshold $\gamma$ is calibrated on the noise-only pseudo-spectrum, whose distribution is explicit. Let $S^{(q)}(g)$ denote the finite-$q$ pseudo-spectrum \eqref{eq:finite_score}.

\begin{lemma}[Noise-only pseudo-spectrum]
\label{lem:null}
Let the columns of $\bm Y$ be i.i.d.\ $\CN(\bm 0,\sigma_n^2\bm I)$ and $L\ge N$, fix $g\in\mathcal G$ and a spectral filter with effective weights $\widetilde h_i$ in \eqref{eq:finite_score}, and let $p_{\rm mix}=N^{-1}\sum_i\widetilde h_i$. Conditioned on the eigenvalues $\bm\lambda=(\lambda_1,\ldots,\lambda_N)$, the vector $(|c_1(g)|^2,\ldots,|c_N(g)|^2)$ is uniformly distributed on the probability simplex, and
\begin{align}
\begin{aligned}
\E\big[S^{(q)}(g)\mid\bm\lambda\big]&=p_{\rm mix},\\
\operatorname{Var}\big[S^{(q)}(g)\mid\bm\lambda\big]&=\frac{\sum_{i}(\widetilde h_i-p_{\rm mix})^2}{N(N+1)}.
\end{aligned}
\label{eq:null_moments}
\end{align}
\end{lemma}
\textit{Proof:} If the columns of $\bm Y$ are i.i.d.\ $\CN(\bm 0,\sigma_n^2\bm I)$, the distribution of $\bm Y$ is invariant under $\bm Y\mapsto\bm V\bm Y$ for every unitary $\bm V$, so that $\Rhat\mapsto\bm V\Rhat\bm V^H$ has the same distribution. For $L\ge N$, the eigenvalues are almost surely distinct, and the eigenvector matrix $\bm U$, with a uniformly random phase assigned to each column, is Haar distributed and independent of the eigenvalues. For a fixed unit vector $\aNF(g)$, $\bm z=\bm U^H\aNF(g)$ is therefore uniformly distributed on the unit sphere of $\mathbb C^N$ and independent of $\bm\lambda$. Writing $\bm z=\bm\xi/\norm{\bm\xi}_2$ with $\bm\xi\sim\CN(\bm 0,\bm I)$, the $|\xi_i|^2$ are i.i.d.\ exponential, so that $(|z_1|^2,\ldots,|z_N|^2)$ follows a Dirichlet$(1,\ldots,1)$ distribution, with $\E|z_i|^2=1/N$, $\operatorname{Var}|z_i|^2=(N-1)/[N^2(N+1)]$, and $\operatorname{Cov}(|z_i|^2,|z_j|^2)=-1/[N^2(N+1)]$ for $i\ne j$. The weights $\widetilde h_i$ depend on $\bm\lambda$ only, so with $S^{(q)}(g)=\sum_i\widetilde h_i|z_i|^2$,
\begin{align*}
\E[S^{(q)}\mid\bm\lambda]&=\frac1N\sum_i\widetilde h_i=p_{\rm mix},\\
\operatorname{Var}[S^{(q)}\mid\bm\lambda]&=\frac{N\sum_i\widetilde h_i^2-(\sum_i\widetilde h_i)^2}{N^2(N+1)}\\
&=\frac{\sum_i(\widetilde h_i-p_{\rm mix})^2}{N(N+1)}.
\end{align*}
Since $0\le\widetilde h_i\le1$, $\sum_i(\widetilde h_i-p_{\rm mix})^2\le N/4$, and the variance is at most $1/[4(N+1)]$.\hfill$\blacksquare$

The conditional mean equals the model-order statistic \eqref{eq:model_order}, and the conditional variance is at most $1/[4(N+1)]$; hence, the noise-only pseudo-spectrum concentrates around $p_{\rm mix}$ as $N$ grows. The thresholds $\gamma$ of Algorithms~\ref{alg:hard} and~\ref{alg:soft} are the empirical $(1-P_{\rm FA})$-quantiles of its maximum over $\mathcal G$.

\subsection{Probability Model and Error Decomposition}
\label{subsec:probmodel}
For Gaussian sources, the snapshots are i.i.d.\ $\CN(\bm 0,\bm R_y)$ conditioned on the parameter vector $\bm x$, which stacks $\{(r_k,\theta_k)\}_{k=1}^K$, and the likelihood is
\begin{align}
p(\bm Y\mid\bm x)=\pi^{-NL}\det(\bm R_y)^{-L}\exp\!\big[-L\Tr(\bm R_y^{-1}\Rhat)\big],
\label{eq:likelihood}
\end{align}
so that $\Rhat$ is a sufficient statistic. Given $\Rhat$, $M$ shots at candidate location $g$ yield the ancilla count $X_g\sim\mathrm{Bin}(M,S_g^{(q)})$, with $S^{(q)}_g=S^{(q)}(g)$, and $\widehat S(g)=X_g/M$; the sampled soft implementation has the same mean and a conditional variance that is not larger, since $h_m^2\le h_m$. Distinct candidate locations use independent shots, so
\begin{align}
p\big(\bm Y,\{X_g\}\mid\bm x\big)=p(\bm Y\mid\bm x)\prod_{g\in\mathcal G}\mathrm{Bin}\big(X_g;M,S_g^{(q)}(\Rhat)\big),
\label{eq:joint_law}
\end{align}
and $\bm x\to\Rhat\to\{X_g\}\to\widehat{\bm x}$ forms a Markov chain. The laws of total expectation and total variance give
\begin{align}
\begin{aligned}
\operatorname{Var}(\widehat S_g)&=\tfrac{1}{M}\E[S_g(1-S_g)]+\operatorname{Var}(S_g),\\
\operatorname{Cov}(\widehat S_g,\widehat S_{g'})&=\operatorname{Cov}(S_g,S_{g'}),
\end{aligned}
\label{eq:moments}
\end{align}
for $g\ne g'$, with $S_g=S^{(q)}_g(\Rhat)$. The shot-noise term is uncorrelated across grid points and decays as $1/M$, whereas the snapshot term is correlated over the main lobe and decays with $L$. A fit over $n_w$ grid points (the fit window) reduces the first term by approximately a factor of $1/n_w$ and leaves the second unchanged.

Let $\Ps^\star$ denote the projector onto $\operatorname{range}(\bm A)$, $S_{\rm s}^\star(g)=\bra{a(g)}\Ps^\star\ket{a(g)}$ the population pseudo-spectrum, and $S_h$ the ideal filtered pseudo-spectrum \eqref{eq:soft_ideal}. The error of the estimated pseudo-spectrum decomposes as
\begin{align}
\widehat S-S_{\rm s}^\star
=\underbrace{\widehat S-S^{(q)}}_{\text{shot noise}}
+\underbrace{S^{(q)}-S_h}_{\text{QPE leakage}}
+\underbrace{S_h-S_{\rm s}}_{\text{filter bias}}
+\underbrace{S_{\rm s}-S_{\rm s}^\star}_{\text{snapshot error}}.
\label{eq:decomposition}
\end{align}
\textit{Filter bias.} With $\eta_{\rm s}=\max_{i\le K}[1-h(\lambda_i)]$ and $\eta_{\rm n}=\max_{i>K}h(\lambda_i)$, the identity $S_h-S_{\rm s}=\sum_{i\le K}[h(\lambda_i)-1]|c_i|^2+\sum_{i>K}h(\lambda_i)|c_i|^2$ yields
\begin{align}
-\eta_{\rm s}S_{\rm s}(g)\le S_h(g)-S_{\rm s}(g)\le\eta_{\rm n}\big(1-S_{\rm s}(g)\big).
\label{eq:filter_bias}
\end{align}
For $h_{\rm H}$ under eigenvalue separation, $\eta_{\rm s}=\eta_{\rm n}=0$; for $h_{\rm S}$, the inequality $(1+e^{x})^{-1}\le e^{-x}$ yields $\eta_{\rm s}\le e^{-(\lambda_K-\lambda_+)/w}$ and $\eta_{\rm n}\le e^{-(\lambda_+-\lambda_{K+1})/w}$. When a signal eigenvalue falls below the edge, $\eta_{\rm s}$ is no longer small; this threshold effect is common to every eigenvalue-based partition. If the signal weights $h(\lambda_i)$, $i\le K$, lie in $[\underline h_{\rm s},\underline h_{\rm s}+\upsilon]$ and the noise weights lie in $[\underline h_{\rm n},\underline h_{\rm n}+\upsilon]$, then
\begin{align}
S_h=\underline h_{\rm n}+(\underline h_{\rm s}-\underline h_{\rm n})S_{\rm s}+\epsilon,\qquad 0\le\epsilon\le\upsilon,
\label{eq:affine}
\end{align}
i.e., an affine function of $S_{\rm s}$ with positive slope plus a residual $\epsilon$. The common-mode offset preserves the maximizers, and only the spread $\upsilon$ competes with the peak margin. \textit{Snapshot error.} With $\bm E=\Rhat-\bm R_y$ and $\varsigma_K$ the smallest nonzero eigenvalue of $\bm A\bm R_s\bm A^H$, the Davis--Kahan $\sin\Theta$ theorem \cite{Davis1970Rotation} yields $\sup_g|S_{\rm s}-S_{\rm s}^\star|\le2\norm{\bm E}_2/\varsigma_K$ when $\norm{\bm E}_2\le\varsigma_K/2$, which is independent of $q$ and $M$ and common to Q-SPARSE and MUSIC.

\begin{lemma}[Leakage, rectangular window]
\label{lem:leakage}
Let $D_\nu=\nu Q\ge2$ denote the guard-band width in bins.
\begin{enumerate}
\item For the soft filter and every $i$,
\begin{align}
\big|\widetilde h_i-h_{\rm S}(\lambda_i)\big|\le\frac{\alpha}{8wQ}\Big(3+\ln\frac{Q}{2}\Big)+\frac{1}{2(D_\nu-1)}.
\label{eq:leak_soft}
\end{align}
\item For the hard-threshold filter, if $|\lambda_i-\lambda_{\rm th}|\ge J\alpha/Q$ with $J\ge2$,
\begin{align}
\big|\widetilde h_i-h_{\rm H}(\lambda_i)\big|\le\frac{1}{2(\min\{J,D_\nu\}-1)}.
\label{eq:leak_hard}
\end{align}
\end{enumerate}
In both cases, $\sup_g|S^{(q)}(g)-S_h(g)|\le\varepsilon_q$, where the leakage bound $\varepsilon_q$ is the largest right-hand side over $i$.
\end{lemma}
\textit{Proof:} Fix $i$ and let $d_m$ be the circular bin distance between $\phi_i$ and $m/Q$. Because $\phi_i\in[\nu,1-\nu]$, every bin with $d_m<D_\nu$ satisfies $\bar\lambda_m-\lambda_i=\alpha(m/Q-\phi_i)$ without wrap-around; hence, $|\bar\lambda_m-\lambda_i|=\alpha d_m/Q$. Call these bins {near} and the others {far}. Since $\sum_m\kappa_q(m\mid\phi_i)=1$,
\begin{align*}
\widetilde h_i-h(\lambda_i)=\sum_m\kappa_q(m\mid\phi_i)\big[h(\bar\lambda_m)-h(\lambda_i)\big].
\end{align*}
\textit{Far bins.} On each side of $\phi_i$, the far bins have distances of at least $D_\nu,D_\nu+1,\ldots$, so by \eqref{eq:kernel_tail} their total probability mass is at most $2\sum_{k\ge0}\frac{1}{4(D_\nu+k)^2}\le\frac12\int_{D_\nu-1}^\infty x^{-2}dx=\frac{1}{2(D_\nu-1)}$, and since $|h(\bar\lambda_m)-h(\lambda_i)|\le1$, they contribute at most this amount.

\textit{Soft filter, near bins.} Since $\sup|h_{\rm S}'|=1/(4w)$, a near bin contributes at most $\frac{\alpha}{4wQ}d_m\kappa_q(m\mid\phi_i)$. The two bins adjacent to $\phi_i$ have $d_m<1$ and contribute at most $\sum_m\kappa_q=1$ to $\sum_md_m\kappa_q$. The other near bins on each side have $d_m\ge j$ for $j=1,\ldots,\lfloor D_\nu\rfloor$, and by \eqref{eq:kernel_tail}, $d_m\kappa_q\le1/(4d_m)\le1/(4j)$, which sums to at most $\frac12(1+\ln D_\nu)$ over both sides. With $D_\nu\le Q/2$, $\sum_{\rm near}d_m\kappa_q\le\frac32+\frac12\ln\frac Q2$, which, combined with the far bins, gives \eqref{eq:leak_soft}.

\textit{Hard-threshold filter.} Let $\lambda_i<\lambda_{\rm th}$; the other case is symmetric. The bins with $h_{\rm H}(\bar\lambda_m)=1$ lie either above $\phi_i$ at a distance of at least $J$, or are reached through the wrap-around point at a distance of at least $Q\phi_i\ge D_\nu$. Their probability mass is bounded as for the far bins with $D_\nu$ replaced by $\min\{J,D_\nu\}$, which gives \eqref{eq:leak_hard}. Finally, $|S^{(q)}-S_h|=|\sum_i(\widetilde h_i-h(\lambda_i))|c_i|^2|\le\varepsilon_q$ because $\sum_i|c_i|^2=1$.\hfill$\blacksquare$

Here, $J$ is the distance of $\lambda_i$ from the threshold, measured in bins. The first term of \eqref{eq:leak_soft} is the product of the Lipschitz constant $1/(4w)$ of the logistic function and the mean absolute bin error, and the second term is the probability mass that crosses the guard band. Hence
\begin{align}
Q\gtrsim\frac{\alpha}{w}\cdot\frac{\ln Q}{8\,\varepsilon_q},
\label{eq:q_rule}
\end{align}
so that the number of phase qubits is determined by the dynamic range $\Gamma=\alpha/w$ and depends on $N$ only through $\Gamma$. Without a guard band, the second term becomes of the order of $1/(4d_{\rm n})$, where $d_{\rm n}=Q\lambda_{K+1}/\alpha$ is the bin index of the noise floor, and wrap-around leakage dominates at high SNR.

\subsection{Shot Noise and Peak Preservation}
\label{subsec:shots}
Given $\Rhat$, $\E[\widehat S]=S^{(q)}$ and, by Hoeffding's inequality \cite{Hoeffding1963}, $\Pr(|\widehat S-S^{(q)}|\ge\varepsilon)\le2e^{-2M\varepsilon^2}$.

\begin{theorem}[Peak preservation]
\label{thm:peak}
Fix $\Rhat$ and let $b\ge\sup_{g\in\mathcal G}|S^{(q)}(g)-S_{\rm s}(g)|$ be a bias bound; the choice $b=\max(\eta_{\rm s},\eta_{\rm n})+\varepsilon_q$ is admissible. Let $g^\star\in\arg\max_{\mathcal G}S_{\rm s}$, let $\mathcal N\subset\mathcal G$ be a neighborhood of $g^\star$, let $\delta\in(0,1)$, and define the peak margin $\Delta=S_{\rm s}(g^\star)-\max_{g\in\mathcal G\setminus\mathcal N}S_{\rm s}(g)$. If $\Delta>2b$ and
\begin{align}
M\ge\frac{\ln(2G/\delta)}{2(\Delta/2-b)^2},
\label{eq:shots_required}
\end{align}
then $\arg\max_{g\in\mathcal G}\widehat S(g)\subseteq\mathcal N$ with probability at least $1-\delta$.
\end{theorem}
The proof is given in Section~S-IV-A of the supplementary material. The theorem applies to each stage of the successive suppression \eqref{eq:nms}, and, by \eqref{eq:affine}, $b$ may be replaced by $\upsilon+\varepsilon_q$ and $\Delta$ by $(\underline h_{\rm s}-\underline h_{\rm n})\Delta$. The margin is determined by the local geometry of the manifold: with the Jacobian $\bm T=[\partial_r\aNF,\partial_\theta\aNF]$ and $\bm\Pi_a^\perp=\bm I-\aNF\aNF^H$, a second-order expansion of the overlap around $g_0$ gives $|\braket{a(g_0+\Delta g)}{a(g_0)}|^2=1-\Delta g^{\mathsf T}\Fm\Delta g+\Oh(\norm{\Delta g}^3)$, where
\begin{align}
\Fm=\mathrm{Re}(\bm T^H\bm\Pi_{a}^{\perp}\bm T)=k_c^2\operatorname{Cov}_n(\nabla_g\psi_n)
\label{eq:metric}
\end{align}
is the Fubini--Study metric of $\{\ket{a(g)}\}$, $\operatorname{Cov}_n$ denotes the covariance over the array elements $n$, and $4\Fm$ is the corresponding QFI matrix \cite{Braunstein1994Statistical}. In the Fresnel regime of a centered ULA, \eqref{eq:fresnel_expansion} gives the leading terms of the diagonal entries
\begin{align}
\begin{aligned}
F_{\theta\theta}&\simeq k_c^2\cos^2\theta\,\frac{d^2(N^2-1)}{12},\\
F_{rr}&\simeq k_c^2\cos^4\theta\,\frac{d^4(N^2-1)(N^2-4)}{720\,r^4}.
\end{aligned}
\label{eq:Frr}
\end{align}
For $N=16$, $f_c=28$~GHz, $d=\lambda_c/2$, $r=0.5$~m, and broadside, $F_{rr}\approx0.40$~m$^{-2}$; consequently, range cells $2.5$~cm apart differ in pseudo-spectrum value by $2.5\times10^{-4}$, and \eqref{eq:shots_required} requires $4.6\times10^{8}$ shots per candidate location ($G=10^4$, $\delta=10^{-2}$). Comparing grid cells one by one is therefore a resource-intensive approach to exploiting the measurement outcomes; the information per shot is carried by the flanks of the main lobe, which is why the refinement of Section~\ref{subsec:order} fits the entire lobe. \textit{Gate noise.} Under a global white-noise model, in which a shot is error-free with probability $\varpi$ and otherwise returns a uniformly random phase-register outcome,
\begin{align}
S_{\rm noisy}(g)\approx\varpi S^{(q)}(g)+(1-\varpi)\,\bar h,\qquad \bar h=\frac1Q\sum_{m=0}^{Q-1}h(\bar\lambda_m).
\label{eq:white_noise}
\end{align}
This affine map preserves the maximizers, shrinks the margin to $\varpi\Delta$, and multiplies the right-hand side of \eqref{eq:shots_required} by $\varpi^{-2}$.

\subsection{Lower Bound}
\label{subsec:limits}
Q-SPARSE processes classical data with quantum circuits, so the relevant object is a classical--quantum state. Let $\bm\sigma_{\bm Y}$ denote the joint state of all registers over all shots for the data $\bm Y$ (for any $q$, $\nu$, window, spectral filter, number of shots, and model-order measurements), and define
\begin{align}
\bm\rho_{\bm x}=\int p(\bm Y\mid\bm x)\,\ket{\bm Y}\bra{\bm Y}\otimes\bm\sigma_{\bm Y}\,d\bm Y,
\label{eq:cq_state}
\end{align}
where $\{\ket{\bm Y}\}$ is the orthonormal basis of a classical register that stores $\bm Y$ at a finite precision; the integral is then a finite sum, and the arguments below do not depend on the precision.

\begin{theorem}[Information conservation]
\label{thm:conservation}
The QFI matrix of $\bm\rho_{\bm x}$ with respect to $\bm x$ equals the Fisher information matrix $\Jm_{\bm Y}(\bm x)$ of the snapshots. Hence, every locally unbiased estimator obtained from any measurement of $\bm\rho_{\bm x}$, in particular from the ancilla-qubit outcomes of Algorithms~\ref{alg:hard} and~\ref{alg:soft}, satisfies
\begin{align}
\operatorname{Cov}(\widehat{\bm x})\succeq\Jm_{\bm Y}^{-1}(\bm x)=\mathrm{CRB}(\bm x).
\label{eq:qcrb_equals_crb}
\end{align}
\end{theorem}
The key step is that $\bm\sigma_{\bm Y}$ does not depend on $\bm x$, so that the symmetric logarithmic derivative is the classical score function acting on $\ket{\bm Y}$. With the source covariance and $\sigma_n^2$ treated as unknown nuisance parameters, $\Jm_{\bm Y}^{-1}$ is the stochastic CRB \cite{Stoica2001SCRB}, the standard benchmark of subspace methods; for $K=1$,
\begin{align}
\mathrm{CRB}=\frac{1+s}{2Ls^2}\,\Fm^{-1},\qquad s=N\snr,
\label{eq:crb_single}
\end{align}
and, using \eqref{eq:Frr}, $d=\lambda_c/2$, and $N\snr\gg1$, the diagonal entries are
\begin{align}
\mathrm{CRB}_\theta\approx\frac{6}{\pi^2\cos^2\theta\,LN^3\snr},\quad
\mathrm{CRB}_r\approx\frac{360\,r^4}{\pi^2\cos^4\theta\,d^2LN^5\snr},
\label{eq:crb_scaling}
\end{align}
so that the range CRB decays as $N^{-5}$ and grows as $r^4$. The angle entry is exact in the Fresnel regime, whereas the range entry neglects the range--angle coupling of $\Fm$, which multiplies it by $1+\sin^2\theta\,\mathrm{Var}_n(x_n^2)/[r^2\mathrm{Var}_n(x_n)]\approx1+D^2\sin^2\theta/(15r^2)$; this factor is below $1.012$ for the scenes of Section~\ref{sec:results}. The proofs of Theorem~\ref{thm:conservation} and of \eqref{eq:crb_single} are given in Section~S-IV-B of the supplementary material.

\begin{theorem}[Finite-shot QCRB of the readout]
\label{thm:finite_shot}
Let $K=1$, let $\widehat{\bm x}$ be unbiased, and let $\widetilde{\bm x}(\bm Y)=\E[\widehat{\bm x}\mid\bm Y]$. Assume that, conditioned on $\bm Y$, the $M_{\rm tot}$ ancilla-qubit outcomes (over all candidate locations) are those of the ideal hard projector onto $\ket{u_1}$, and that $\widehat{\bm x}$ is locally unbiased for $\widetilde{\bm x}$ under the shift $\ket{u_1}\mapsto\ket{a(\widetilde{\bm x}+\bm t)}$, $\bm t\in\mathbb R^2$. Then
\begin{align}
\E\big[(\widehat{\bm x}-\bm x)(\widehat{\bm x}-\bm x)^{\mathsf T}\big]\succeq\mathrm{CRB}+\E\big[(4M_{\rm tot}\Fm(\widetilde{\bm x}))^{-1}\big],
\label{eq:two_stage}
\end{align}
and, for $\widetilde{\bm x}\approx\bm x$, the QCRB of Q-SPARSE is
\begin{align}
\begin{aligned}
\mathrm{QCRB}&=\Big[\frac{1+s}{2Ls^2}+\frac{1}{4M_{\rm tot}}\Big]\Fm^{-1}\\
&=\Big[1+\frac{Ls^2}{2M_{\rm tot}(1+s)}\Big]\mathrm{CRB}.
\end{aligned}
\label{eq:qcrb_single}
\end{align}
\end{theorem}
The proof, given in Section~S-IV-C of the supplementary material, combines the classical CRB with the QCRB for measurements on independent copies \cite{Giovannetti2006Metrology}. The shift-family assumption models $\ket{u_1}$ as a point of the steering manifold; this holds as $L\to\infty$, and at a finite $L$ the overlap $|\braket{u_1}{a}|^2$ is given by \eqref{eq:spiked}. Theorem~\ref{thm:conservation} gives $\mathrm{QCRB}=\mathrm{CRB}$ for an unrestricted measurement of $\bm\rho_{\bm x}$; the second term of \eqref{eq:qcrb_single} is the cost of the Q-SPARSE readout. The readout is data-limited (snapshot-limited) when $M_{\rm tot}\gg Ls^2/(2(1+s))\approx LN\snr/2$; i.e., the total shot budget must grow linearly with the number of snapshots, the array size, and the SNR. For the grid search, $M_{\rm tot}=GM$.

\subsection{Computational Complexity}
\label{subsec:complexity}
The classical rows of Table~\ref{tab:complexity} count floating-point operations (flops), whereas the quantum rows count logical gates or block-encoding queries plus classical preprocessing; the table therefore compares asymptotic scaling, and not wall-clock time. All rows are stated for the accuracy requirement of Theorem~\ref{thm:peak}. Forming $\Rhat$ costs $\Oh(LN^2)$ and its EVD costs $\Oh(N^3)$, after which noise-subspace MUSIC costs $\Oh(GN(N-K))$; the signal form \eqref{eq:sscore} needs only the $K$ leading left singular vectors of $\bm Y$, so the classical cost per candidate location is $\Theta(NK)$. For Q-SPARSE, the dynamic range is
\begin{align}
\Gamma=\frac{\alpha}{w}=\frac{\alpha_0}{(1-2\nu)\beta\lambda_+}\lesssim\frac{(1+\snr)\min\{N,L\}}{\beta(1-2\nu)},
\label{eq:Gamma}
\end{align}
where the inequality follows from $\alpha_0=\Tr(\Rhat)\approx N\sigma_n^2(1+\snr)$ and $\lambda_+\ge\sigma_n^2\max\{1,N/L\}$. One shot costs $C_A$ for the steering-state preparation, $\Oh(Q)$ block-encoding queries, each of cost $C_Y$, for the controlled powers, and $\operatorname{poly}(q)$ gates for the inverse QFT and the spectral filter. Let $b_h=\max(\eta_{\rm s},\eta_{\rm n})$ denote the filter bias and $\varepsilon_b$ the leakage budget. Choosing $Q=\tOh(\Gamma/\varepsilon_b+1/(\nu\varepsilon_b))$ according to Lemma~\ref{lem:leakage}, which ensures $\varepsilon_q\le\varepsilon_b$, and $M$ according to \eqref{eq:shots_required} with $b=b_h+\varepsilon_b$, \SSQ{} returns a peak in $\mathcal N$ with probability at least $1-\delta$ using
\begin{align}
\tOh(NL)+\tOh\!\left[\frac{G\,\ln(G/\delta)}{(\Delta/2-b)^2}\Big(C_A+C_Y\frac{\Gamma}{\varepsilon_b}\Big)\right]
\label{eq:total_cost}
\end{align}
operations, none of which prepares an eigenstate. With a coherent ancilla and amplitude estimation \cite{Brassard2002AE}, the factor $(\Delta/2-b)^{-2}$ is reduced to $(\Delta/2-b)^{-1}$. For \HS{}, the leakage condition replaces $\Gamma$ by $\Gamma_{\rm H}=J\alpha/\min_i|\lambda_i-\lambda_{\rm th}|$, which is unbounded when an eigenvalue lies at the edge; this is the complexity counterpart of the instability that motivates the soft filter. Implementing a dense (generic) unitary $\bm U_R^{2^j}$ on $n_s$ qubits requires $\Oh(4^{n_s})$ two-qubit gates \cite{Shende2006Synthesis}, which is the validation approach adopted in the hardware experiment of Section~\ref{subsec:hardware}.

\begin{table}[ht!]
\centering
\caption{Leading computational costs of near-field subspace methods (AE: amplitude estimation)}
\label{tab:complexity}
\renewcommand{\arraystretch}{1.0}
\footnotesize
\begin{tabular}{@{}p{0.30\columnwidth}p{0.66\columnwidth}@{}}
\toprule
Method & Leading cost (data access)\\
\midrule
NF-MUSIC (EVD) & $\Oh(LN^2+N^3+GN(N-K))$ flops ($\bm Y$ in memory)\\
Signal projector & $\Oh(NL\min\{N,L\}+GNK)$ flops ($\bm Y$ in memory)\\
Dense-unitary QPE & $\Oh(LN^2+N^3)$ flops $+\ \Oh(GMqN^2)$ gates\\
\HS{} (sampled) & $\tOh(NL)+\tOh[GM(C_A+C_Y\Gamma_{\rm H})]$ (A1)\\
\SSQ{} (sampled) & $\tOh(NL)+\tOh[GM(C_A+C_Y\Gamma/\varepsilon_b)]$ (A1)\\
\SSQ{} (AE) & $\tOh(NL)+\tOh[G(\Delta/2-b)^{-1}(C_A+C_Y\Gamma/\varepsilon_b)]$ (A1)\\
\bottomrule
\end{tabular}
\end{table}

\textit{Interpretation.} With $\varepsilon_b\propto\Delta$, $b_h\ll\Delta$, and $C_A=\Oh(\log^2N)$, the per-candidate cost of sampled \SSQ{} is $\tOh(\Delta^{-2}\ln(G/\delta)[\log^2N+\Gamma\Delta^{-1}\log(NL)])$, compared with $\Theta(NK)$ classically. In the snapshot-rich regime $L\ge N$, $\Gamma=\Theta(N(1+\snr)/\beta)$, and the logarithmic dependence on $N$ suggested by the qubit count is offset by the growth of the signal eigenvalues with $N\snr$. In the snapshot-limited regime $L\ll N$, $\Gamma\approx L(1+\snr)/\beta$, and a per-candidate advantage requires
\begin{align}
NK\gg\frac{L(1+\snr)\ln(G/\delta)}{\beta\,\Delta^3}\,\operatorname{polylog}(NL).
\label{eq:advantage_regime}
\end{align}
For $\Delta=0.1$, $L=16$, $10$~dB, $\beta=0.2$, and $\ln(G/\delta)\approx15$, the right-hand side is about $1.3\times10^{7}$, beyond current array sizes; the statement also assumes A1 and fault-tolerant circuits of depth $\Oh(\Gamma/\varepsilon_b)$. Because $\Rhat/\Tr(\Rhat)$ has rank at most $L$ and the memory of A1 supports length-squared sampling, quantum-inspired classical algorithms can evaluate $\bra{a}f(\Rhat)\ket{a}$ for a matrix function $f$ in time polynomial in $L$ and poly-logarithmic in $N$ \cite{Tang2019Dequantized}; \eqref{eq:advantage_regime} therefore describes, at most, a polynomial advantage.

\section{Simulation and Hardware Results}
\label{sec:results}
\subsection{Simulation Setup and Performance Metrics}
\label{subsec:setup}
The exact model \eqref{eq:exact_distance}--\eqref{eq:steering} is used throughout. We set $f_c=28$~GHz, $d=\lambda_c/2$, $\sigma_n^2=1$, and the baseline configuration $(N,K,L)=(64,5,100)$. The range interval is scaled with the Rayleigh distance $r_{\rm R}$ so that every array operates over the same portion of its radiative near field: it is $[0.15,1]$~m for $N=16$ and $[2.65,17.6]$~m for $N=64$ ($r_{\rm R}=21.2$~m). Source locations are drawn uniformly in range, with a margin of $2.5$~cm at $N=16$ scaled likewise, and in angle over $|\theta|\le60^\circ$, subject to a pairwise coherence $|\braket{a(r_k,\theta_k)}{a(r_{k'},\theta_{k'})}|^2\le0.5$. The source waveforms are i.i.d.\ $\CN(0,p)$ with power $p=N\sigma_n^2\snr/K$, which corresponds to the stochastic signal model underlying the CRB. The SNR is varied through $p$ with $\sigma_n^2=1$ fixed, and the scenes of Fig.~\ref{fig:snr} are reused at every SNR. The search grid is uniform in $(u,v)=(\sin\theta,1/r)$ for $|\theta|\le70^\circ$, with step sizes $\sqrt{\epsilon_u/F_{uu}}$ and $\sqrt{\epsilon_v/F_{vv}}$, where $F_{uu}$ and $F_{vv}$ are the largest diagonal entries of the exact metric \eqref{eq:metric} in $(u,v)$ over the source region ($|\theta|\le60^\circ$, $r$ in the range interval), $\epsilon_u=0.015$ and $\epsilon_v=0.010$ are the coherence losses per step, and two guard cells are added in range; for $N=64$, $G=10728$ ($894$ angles, $12$ ranges). Both variants employ $q=10$, $\nu=1/16$, $\alpha_0=1.05\,\lambda_1$ (which reduces $\Gamma$ in \eqref{eq:Gamma} by the factor $\Tr(\Rhat)/(1.05\lambda_1)$), the rectangular window, $M=M_K=2\times10^4$, and $\beta=0.2$; all methods use $\rho_{\rm nms}=0.5$ and $\rho_{\rm fit}=0.9$. The pseudo-spectra follow the finite-$q$ mixture \eqref{eq:finite_score} with binomial ancilla counts \eqref{eq:joint_law} (Section~\ref{subsec:implementation}). For estimation, every method returns $K$ peaks, and NF-MUSIC is implemented in the signal-projector form \eqref{eq:sscore} with the true $K$. Each point is averaged over $400$ scenes ($100$ for $N\ge128$ and $1000$ for $K=1$). Estimates are assigned to sources by the Hungarian algorithm. Defining the azimuth as $\omega=90^\circ-\theta$, the normalized mean-square error (NMSE) is
\begin{align}
\NMSE_z=\frac{\sum(\widehat z-z)^2}{\sum z^2},\qquad z\in\{r,\omega\},
\label{eq:nmse}
\end{align}
where the sums run over all scenes and all assigned pairs, without gating, and the azimuth $\omega\in[30^\circ,150^\circ]$ is measured from the array axis so that $z>0$ in both coordinates. Error bars show $95\%$ confidence intervals. A source is declared detected when $|\widehat\theta-\theta|\le2^\circ$ and $|\widehat r-r|$ is within a range gate of $8$~cm at $N=16$, scaled with $r_{\rm R}$ ($1.41$~m at $N=64$).

\begin{figure*}[ht!]
\centering
\includegraphics[width=0.9\textwidth]{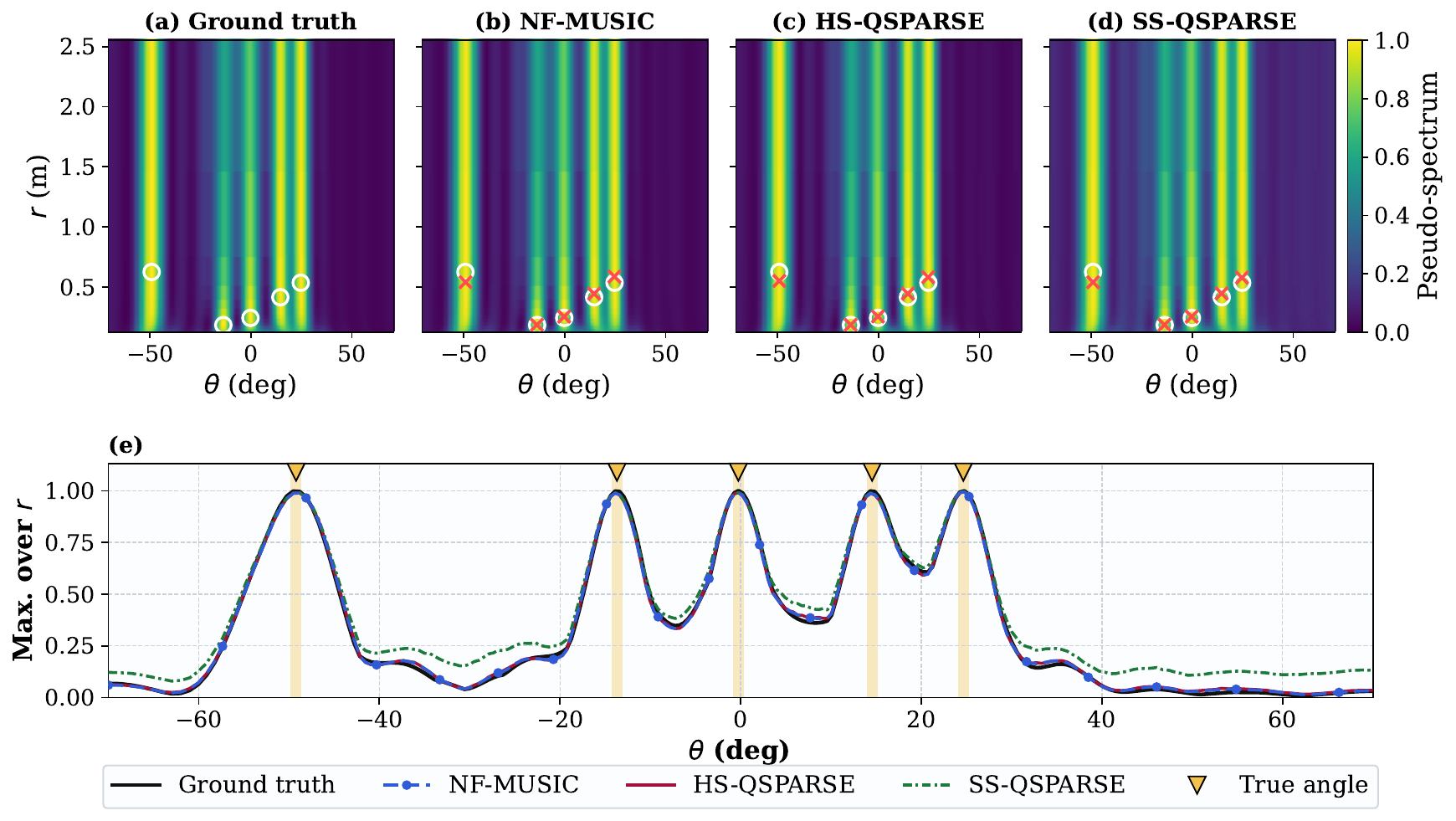}
\caption{A single scene with $N=16$, $K=5$, $L=100$, $M=2\times10^4$, and an SNR of $5$~dB ($G=3016$). (a) Noise-free signal-subspace pseudo-spectrum; (b)--(d) estimated pseudo-spectra, with true source locations (circles) and estimates (crosses); (e) maximum of each pseudo-spectrum over range, with the true angles (triangles).}
\label{fig:spectra}
\end{figure*}

\subsection{Pseudo-Spectra}
\label{subsec:spectra}
Fig.~\ref{fig:spectra} shows a single scene evaluated on the full polar grid. The five signal eigenvalues ($16.9$ to $8.9$) lie above $\lambda_+=1.96$, and the sixth eigenvalue is $1.47$, so both spectral filters isolate the signal subspace. The three pseudo-spectra resolve all five sources, with angle errors of at most $0.1^\circ$ and range errors of $3$~mm to $8.6$~cm, the largest for the farthest and most oblique source, as the factor $r^4/\cos^4\theta$ in \eqref{eq:crb_scaling} predicts. The soft filter raises the pseudo-spectrum by a common-mode offset of about $0.1$ (Fig.~\ref{fig:spectra}(e)) and leaves the peak locations unchanged, as predicted by \eqref{eq:affine}.

\begin{figure*}[ht!]
\centering
\begin{minipage}{0.48\textwidth}\centering
\includegraphics[width=\linewidth]{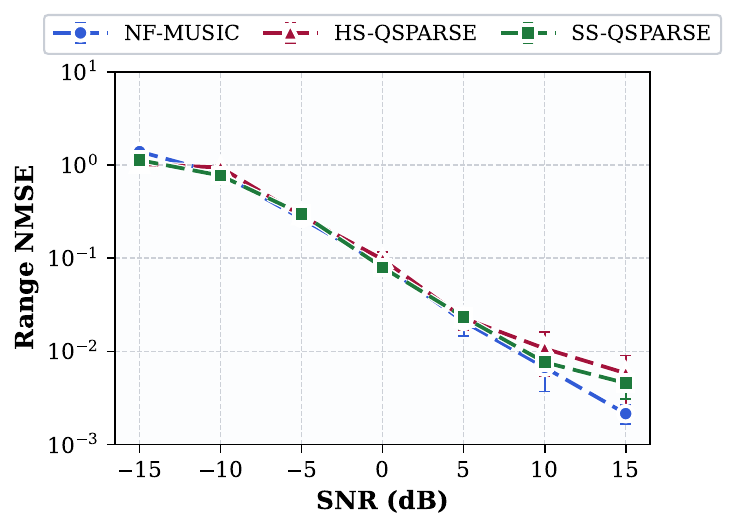}\\[-1pt]{\footnotesize (a)}
\end{minipage}\hfill
\begin{minipage}{0.48\textwidth}\centering
\includegraphics[width=\linewidth]{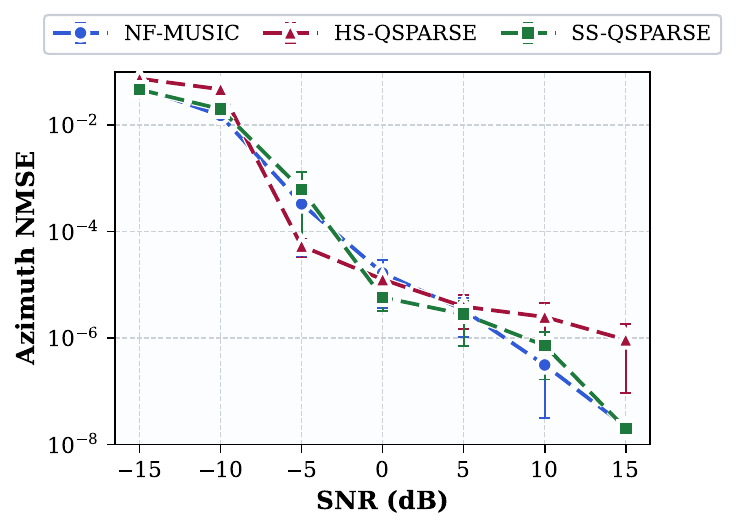}\\[-1pt]{\footnotesize (b)}
\end{minipage}
\caption{(a) Range and (b) azimuth NMSE versus SNR ($N=64$, $K=5$, $L=100$, $M=2\times10^4$, $400$ scenes per point, $95\%$ confidence intervals).}
\label{fig:snr}
\end{figure*}

\subsection{Accuracy Versus SNR}
\label{subsec:accuracy}
Fig.~\ref{fig:snr} compares the three methods under the baseline configuration; every NMSE decreases monotonically with SNR. In range, the NMSEs of \HS{} and \SSQ{} remain within factors of $1.14$ and $1.11$ of that of NF-MUSIC at $0$ and $5$~dB. At $15$~dB, they are $5.8\times10^{-3}$ and $4.6\times10^{-3}$, compared with $2.1\times10^{-3}$ for NF-MUSIC. In azimuth, the confidence intervals of the three methods overlap from $-5$ to $5$~dB, with NMSEs of $2.8$ to $3.9\times10^{-6}$ at $5$~dB. At $15$~dB, NF-MUSIC and \SSQ{} reach $2.2\times10^{-8}$ and $2.0\times10^{-8}$, whereas \HS{} reaches $9.3\times10^{-7}$, and its confidence interval is as wide as its mean, which indicates that a few scenes dominate this value. With $q$ fixed, the bin width $\alpha/Q\propto\lambda_1$ grows with $N\snr/K$ and reaches $0.5\sigma_n^2$ at $15$~dB, so noise eigenvalues within a few bins of $\lambda_+$ leak across the hard threshold (Lemma~\ref{lem:leakage}); this explains the slower decrease of \HS{} above $5$~dB. The logistic filter varies smoothly across $\lambda_+$ and is less sensitive to this leakage, and \eqref{eq:leak_hard} prescribes a larger $q$ for \HS{} at high SNR. Below $0$~dB, a source whose sample eigenvalue falls below $\lambda_+$ is missed by every edge-based rule ($\eta_{\rm s}$ in \eqref{eq:filter_bias}), whereas NF-MUSIC is given the true $K$: at $-10$~dB, the azimuth NMSE is $4.7\times10^{-2}$ for \HS{} and $1.5\times10^{-2}$ for NF-MUSIC, and the soft filter loses less of the signal subspace ($2.0\times10^{-2}$). At $-15$~dB, all range NMSEs are of order one, which indicates the threshold region.

\begin{figure*}[t]
\centering
\includegraphics[width=0.85\textwidth]{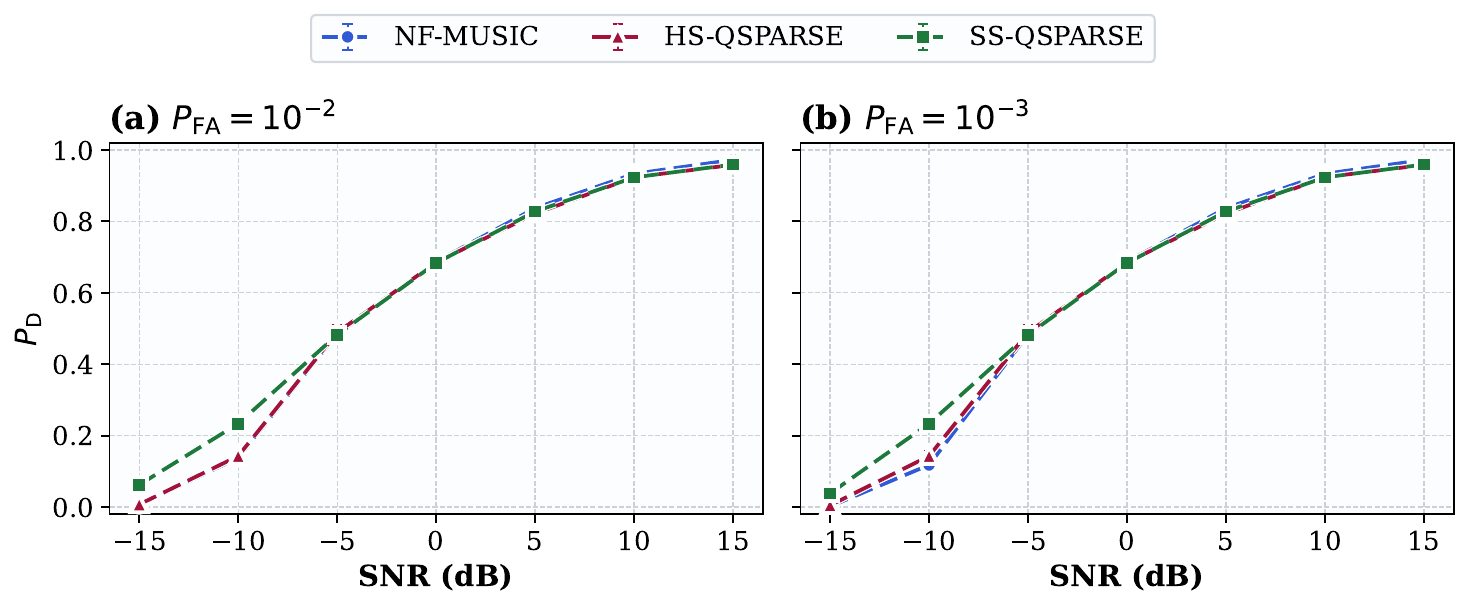}
\caption{Detection probability versus SNR at (a) $P_{\rm FA}=10^{-2}$ and (b) $P_{\rm FA}=10^{-3}$ ($N=64$, $K=5$, $L=100$, $400$ scenes per point, thresholds calibrated on $6000$ noise-only scenes, $95\%$ confidence intervals).}
\label{fig:pd}
\end{figure*}

\subsection{Detection Performance}
\label{subsec:detection}
We report the detection probability $P_{\rm D}$, the fraction of sources declared within the detection gates, at a given false-alarm probability $P_{\rm FA}$, the probability that a noise-only scene yields at least one declared source. Each detector uses its own model-order estimate and a threshold calibrated on $6000$ noise-only scenes. NF-MUSIC declares $\widehat K=\#\{i:\lambda_i/\sigma_n^2>\gamma_\lambda\}$ peaks, which amounts to a largest-eigenvalue test with a calibrated threshold $\gamma_\lambda$, whereas the proposed variants follow Algorithms~\ref{alg:hard} and~\ref{alg:soft}. On $2000$ fresh noise-only scenes, the empirical false-alarm rates of NF-MUSIC, \HS, and \SSQ{} are $0.0090$, $0.0070$, and $0.0065$ at $P_{\rm FA}=10^{-2}$ and $0.0010$, $0.0020$, and $0$ at $10^{-3}$, consistent with the nominal levels for this number of scenes. From $-5$~dB upward, the three $P_{\rm D}$ curves agree within $0.015$ ($0.48$ at $-5$~dB, $0.69$ at $0$~dB, and $0.96$ to $0.97$ at $15$~dB, Fig.~\ref{fig:pd}) and coincide at the two $P_{\rm FA}$ values: the declared sources are limited by the model-order estimate and the detection gates, not by $\gamma$. At $-15$ and $-10$~dB, \SSQ{} detects more sources ($0.23$ compared with $0.14$ at $-10$~dB). Its soft model-order estimator accumulates the weights of the noise eigenvalues (Section~\ref{subsec:order}), so that $\widehat K>K$, and \SSQ{} declares $3.8$ to $5.5$ peaks per scene that fall outside the gates from $-10$~dB upward, compared with at most $2.5$ for \HS{} and NF-MUSIC. At $15$~dB, \HS{} declares $1.3$ such peaks compared with $0.14$ for NF-MUSIC, a consequence of the comparator leakage discussed in Section~\ref{subsec:accuracy}.

\subsection{Array Size, Number of Sources, and Snapshots}
\label{subsec:sweeps}
The sweeps at $0$~dB are given in Section~S-I of the supplementary material. In azimuth, the NMSE of all methods decreases from $3.6\times10^{-4}$ (NF-MUSIC) and $1.8$ to $1.9\times10^{-3}$ (variants) at $N=16$, where the smaller signal eigenvalues of coherent source pairs approach $\lambda_+$, to $7.3$ to $8.0\times10^{-7}$ at $N=256$. The range NMSE decreases slowly, from about $0.4$ to between $0.023$ and $0.036$, because the range interval grows with $r_{\rm R}\propto N^2$ and, by \eqref{eq:crb_scaling}, $\mathrm{CRB}_r/r^2\propto r^2/N^5\propto N^{-1}$. As $K$ grows, the per-source eigenvalue $N\snr/K$ decreases, and at $K=13$ the azimuth NMSE of the variants is $2.1$ to $2.6$ times that of NF-MUSIC, which is given the true $K$. At $L=5$, which violates \eqref{eq:identifiability} since $K=L$, all methods fail. For $L=1000$, \HS{} matches NF-MUSIC ($3.6\times10^{-8}$), whereas \SSQ{} saturates at $1.6\times10^{-6}$: the logistic weights of the noise eigenvalues range from $0.04$ to $0.5$, a spread $\upsilon$ in \eqref{eq:affine} that decreases only as $\sqrt{N/L}/\beta$.

\begin{figure*}[ht!]
\centering
\includegraphics[width=0.80\textwidth]{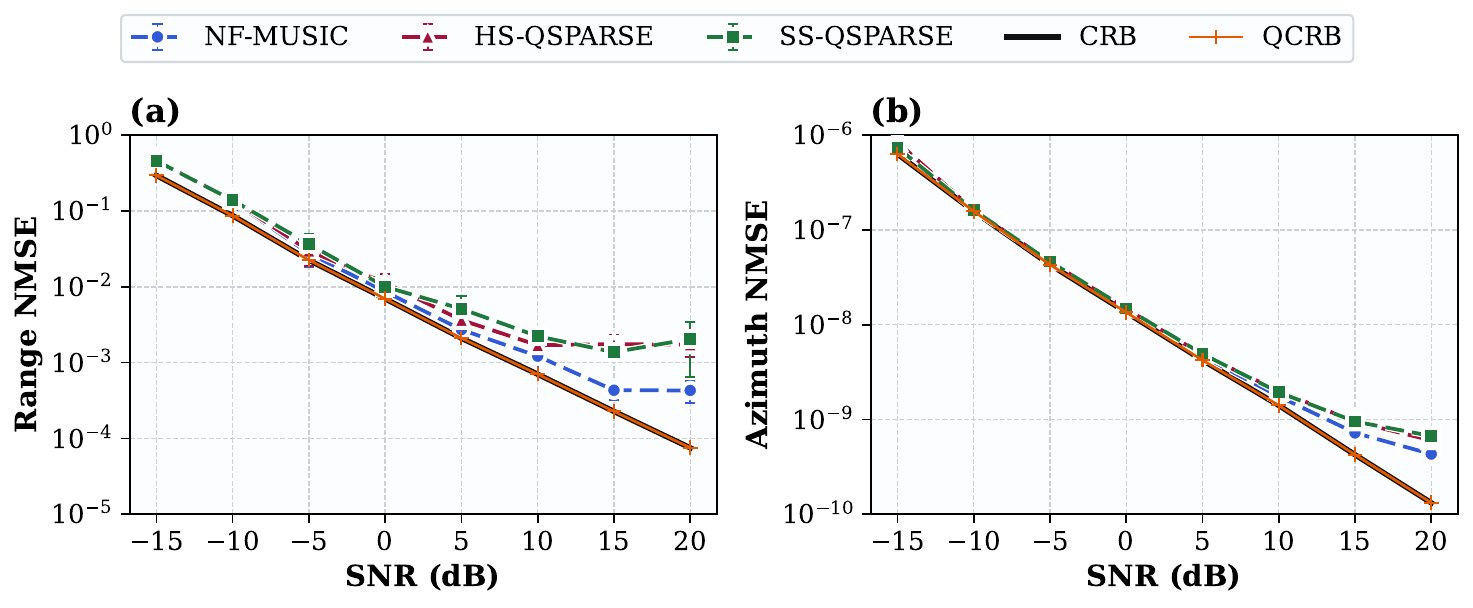}
\caption{Single-source (a) range and (b) azimuth NMSEs of NF-MUSIC, \HS, and \SSQ{} (dashed, $M=2\times10^4$) compared with the stochastic CRB and the QCRB of the readout \eqref{eq:qcrb_single} with $M_{\rm tot}=GM$ (solid); $N=64$, $L=100$, $K=1$, $1000$ scenes per point, $95\%$ confidence intervals. The two bounds coincide on this scale.}
\label{fig:bound}
\end{figure*}

\subsection{Accuracy Against the CRB and the QCRB}
\label{subsec:bounds_results}
Fig.~\ref{fig:bound} considers the single-source case. The bounds are plotted as $\sum\mathrm{CRB}_z/\sum z^2$ over the same scenes as the NMSE, with $\mathrm{CRB}_\omega$ in squared degrees. With $M_{\rm tot}=GM=2.1\times10^8\gg LN\snr/2$ ($3.2\times10^5$ at $20$~dB), the QCRB of the readout \eqref{eq:qcrb_single} exceeds the CRB by at most $0.15\%$ (at $20$~dB), so the two curves coincide; at this shot budget, the quantum readout incurs no loss in accuracy relative to the information contained in the data. Every NMSE lies above the CRB. In azimuth, the three estimators are within $1.03$ to $1.16$ times the CRB from $-10$ to $5$~dB and $3.3$, $4.6$, and $5.1$ times (NF-MUSIC, \HS, \SSQ) at $20$~dB. In range, the factors are $1.2$ to $1.6$ from $-10$ to $0$~dB. From $15$~dB onward, the NMSE of NF-MUSIC saturates at $4.3\times10^{-4}$ and those of the variants lie between $1.4$ and $2.1\times10^{-3}$, compared with $7.5\times10^{-5}$ for the CRB at $20$~dB. The NF-MUSIC floor is a bias of the shared grid-and-fit extraction ($12$ range cells); the higher floor of the variants is consistent with the shot-noise term in \eqref{eq:moments} and the leakage term in Lemma~\ref{lem:leakage}, whose $\Gamma$ grows with $N\snr$. Since \eqref{eq:qcrb_single} counts the shots at all $G=10728$ candidate locations, most outside the main lobe, a grid search does not attain it.

\subsection{Experiment on IBM Quantum Hardware}
\label{subsec:hardware}
\textit{Setup.} We executed Algorithms~\ref{alg:hard} and~\ref{alg:soft} on the IBM quantum processor \texttt{ibm\_marrakesh} \cite{Kandala2017HEVQE,Kim2023Utility,Laskar2025QTS} via Qiskit Runtime \cite{Qiskit2024}. The identifiability condition \eqref{eq:identifiability} with $K=6$ requires $N>6$, the system register requires $N=2^{n_s}$, and the dense controlled powers scale as $\Oh(4^{n_s})$ (Section~\ref{subsec:complexity}); hence $N=8$ ($n_s=3$). With $q=3$ and $\nu=1/8$, the guard band is $D_\nu=1$ bin, below the value $D_\nu\ge2$ assumed in Lemma~\ref{lem:leakage}; the sufficiency of this phase register is verified empirically below. Each candidate location uses a six-qubit circuit (Fig.~\ref{fig:circuit} without the ancilla qubit; the phase-register outcome is weighted by $h_m$ classically) with a generic state preparation. Two scenes contain $K=3$ and $K=6$ sources at $0.07$ to $0.18$~m ($r_{\rm R}=0.26$~m), off the grid of $29$ angles and three ranges, with $f_c=28$~GHz, $L=64$, and $10$~dB. The $174$ transpiled circuits (about $231$ two-qubit gates, depth about $885$) were run with dynamical decoupling, Pauli twirling, and $10^4$ shots each. For $M<10^4$, $M$ recorded shots are resampled with replacement, $200$ times per point. Section~S-III of the supplementary material gives the details.

\begin{figure*}[ht!]
\centering
\begin{minipage}{0.48\textwidth}\centering
\includegraphics[width=\linewidth]{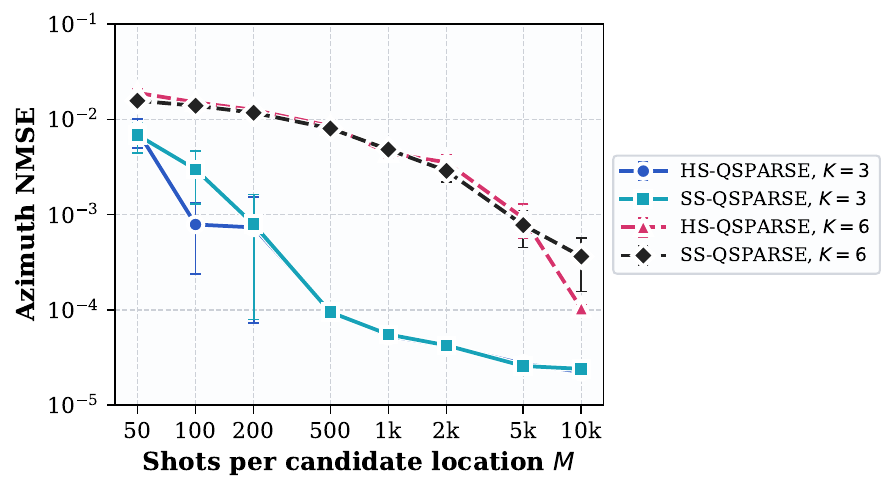}\\[-1pt]{\footnotesize (a)}
\end{minipage}\hfill
\begin{minipage}{0.48\textwidth}\centering
\includegraphics[width=\linewidth]{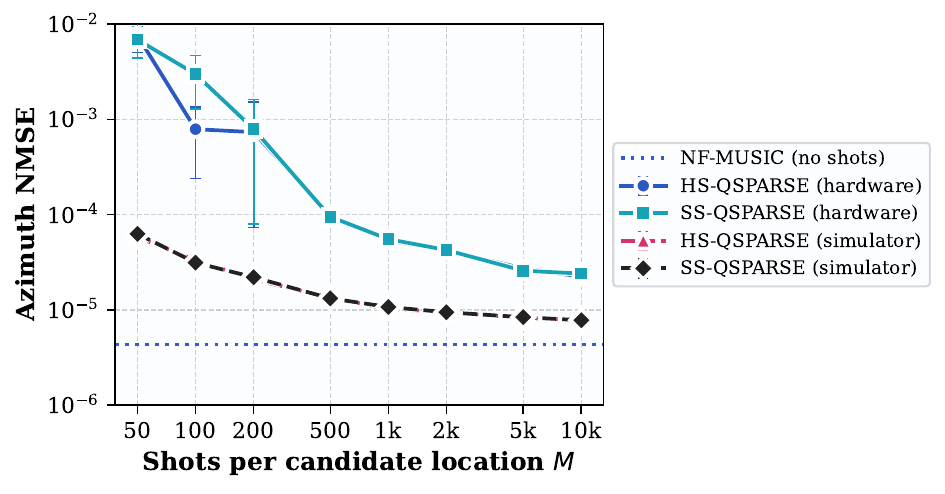}\\[-1pt]{\footnotesize (b)}
\end{minipage}
\caption{Azimuth NMSE versus the number of shots per candidate location on \texttt{ibm\_marrakesh} ($N=8$, $q=3$, six qubits, $L=64$, $10$~dB, $87$ candidate locations per scene, $95\%$ confidence intervals over $200$ resamples). (a) Hardware results for $K=3$ and $K=6$. (b) $K=3$: hardware, noiseless simulation of the same circuits, and NF-MUSIC on the same sample covariance matrix, which uses no shots and serves as a reference.}
\label{fig:hw}
\end{figure*}

\textit{Results.} For $K=3$, the hardware azimuth NMSE decreases from $7.6\times10^{-3}$ at $M=50$ to $2.2\times10^{-5}$ (\HS) and $2.4\times10^{-5}$ (\SSQ) at $M=10^4$ (Fig.~\ref{fig:hw}(a)). For $K=6$, it decreases from $1.9\times10^{-2}$ (\HS) and $1.6\times10^{-2}$ (\SSQ) to $1.0\times10^{-4}$ and $3.6\times10^{-4}$, respectively. The NMSEs of the two spectral filters differ by at most $8\%$ for $K=3$ from $M=200$ onward and by at most $23\%$ for $K=6$ up to $M=5000$; at $M=10^4$, \HS{} is lower by a factor of $3.5$ for $K=6$. At $N=8$, the range NMSE is about $0.55$ ($K=3$) and $0.77$ ($K=6$); larger arrays are characterized by the simulations above.

Fig.~\ref{fig:hw}(b) adds a noiseless statevector simulation of the same circuits, with the same shot numbers, resampling, and extraction, and NF-MUSIC on the same $\Rhat$ and grid. The simulated NMSE decreases from $5.8\times10^{-5}$ (\HS) and $6.3\times10^{-5}$ (\SSQ) at $M=50$ to $7.9\times10^{-6}$ and $7.8\times10^{-6}$ at $M=10^4$, and NF-MUSIC, which uses the $L=64$ snapshots and no shots, yields $4.3\times10^{-6}$. With exact outcome probabilities, the same $q=3$ circuits give $4.31\times10^{-6}$ for \HS, which equals the NF-MUSIC value to within $1\%$; hence, the remaining gap in the simulation is attributable to shot noise. The simulated NMSE flattens above $2\times10^3$ shots because all resamples come from one $10^4$-shot record. The NMSE obtained on hardware with $10^4$ shots equals the simulated NMSE at $100$ to $200$ shots; at this circuit depth, device noise therefore incurs an overhead of approximately $50$ to $100$ in the number of shots. Under \eqref{eq:white_noise}, this overhead corresponds to $\varpi\approx0.10$ to $0.14$, reflecting readout errors and decoherence in addition to two-qubit gate errors.

\section{Conclusions}
\label{sec:conclusion}
Near-field MUSIC can be realized as a quantum measurement of signal-subspace membership, with the steering state as the only QPE input and a spectral filter on the phase register. Each error term of the pipeline is linked to the resource that controls it, and the finite-shot QCRB exceeds the stochastic CRB by $0.15\%$ at the shot budgets used here. With the exact spherical-wave model and $64$ antenna elements, both variants track NF-MUSIC in azimuth and detection above the threshold SNR, and in range up to $5$~dB; with $q=10$, their range NMSE and the azimuth NMSE of \HS{} decrease more slowly at higher SNR, consistent with the phase-register leakage quantified by Lemma~\ref{lem:leakage}. On IBM hardware, a six-qubit implementation estimates the azimuths of three and six sources with NMSEs of $2.2\times10^{-5}$ and $1.0\times10^{-4}$, respectively.

The analysis and the results yield four design guidelines. (i) Choose $\nu$ such that $D_\nu=\nu Q\ge10$, which suppresses wrap-around leakage (Lemma~\ref{lem:leakage}), and select $q$ according to \eqref{eq:q_rule} for \SSQ{} and \eqref{eq:leak_hard} for \HS{} at the largest $N\snr/K$ of interest, because a coarse comparator overestimates the model order at high SNR. (ii) Prefer \HS{} when the eigengap at $\lambda_+$ is large and \SSQ{} when sample eigenvalues approach $\lambda_+$. \SSQ{} detects more weak sources, but its model-order estimator overestimates $K$; its declared peaks must therefore be limited by $\gamma$, calibrated on its own noise-only pseudo-spectrum (Lemma~\ref{lem:null}). (iii) Fit the main lobe instead of comparing individual grid cells, and keep $M_{\rm tot}\gg LN\snr/2$, so that the readout is data-limited (Theorem~\ref{thm:finite_shot}). (iv) On current processors, budget for the noise-induced shot overhead, a factor of $50$ to $100$ at a depth of about $900$ in our experiment.

Three limitations remain. First, the finite-shot QCRB of the readout (Theorem~\ref{thm:finite_shot}) and the comparison with the bounds (Fig.~\ref{fig:bound}) are restricted to a single source, where all pseudo-spectra, including that of NF-MUSIC, share a bias floor due to the grid-and-fit extraction at high SNR. Second, the complexity statements hold only under the data-access model A1, and quantum-inspired classical algorithms limit any benefit to a polynomial one. Third, the hardware experiment uses dense controlled powers and generic state preparation, which restricts it to $N=8$. Extensions include structured steering-state preparation, coherent search over the polar grid, QSVT-based filtering \cite{Gilyen2019QSVT}, and wideband steering states.

\section*{Acknowledgment}
We thank the support of KTH Library for supporting the research and any applicable publication fees. We acknowledge the use of IBM Quantum services (Open Plan) for the hardware experiments of this work. The authors used Claude (Anthropic) to assist with language editing and benchmarking with literature.

\bibliographystyle{IEEEtran}
\bibliography{references}

\clearpage
\setcounter{section}{0}\setcounter{subsection}{0}
\setcounter{figure}{0}\setcounter{table}{0}\setcounter{equation}{0}
\renewcommand{\thesection}{S-\Roman{section}}
\renewcommand{\thefigure}{S\arabic{figure}}
\renewcommand{\thetable}{S\arabic{table}}
\renewcommand{\theequation}{S\arabic{equation}}
\renewcommand{\theHsection}{S\arabic{section}}
\renewcommand{\theHsubsection}{S\arabic{section}.\arabic{subsection}}
\renewcommand{\theHfigure}{S\arabic{figure}}
\renewcommand{\theHtable}{S\arabic{table}}
\renewcommand{\theHequation}{S\arabic{equation}}
\twocolumn[{\begin{center}
{\LARGE Supplementary Material \par}
\vspace{1.5em}
\end{center}}]

\noindent This document supplements the main paper with three groups of results and the proofs of the theorems. Section~\ref{sec:sweeps} reports the sweeps over the array size, the number of sources, and the number of snapshots that Section~V-E summarizes (Figs.~\ref{fig:sweep_n}--\ref{fig:sweep_l}). Section~\ref{sec:values} gives the numerical values behind Figs.~4--6 and discusses features of these figures that the main paper states only briefly. Section~\ref{sec:hw} describes the hardware experiment of Section~V-G: the configuration, the scenes, the circuits before and after transpilation, and the numerical results. Section~\ref{sec:proofs} gives the proofs of Theorems~1--3. Figure, table, equation, and section numbers without the prefix ``S'' refer to the main paper.

\section{Parameter Sweeps}
\label{sec:sweeps}
\subsection{Setting}
All simulations follow Section~V-A. The exact spherical-wave model is used in the data, in the estimators, and in the bounds, with $f_c=28$~GHz, $d=\lambda_c/2$, and $\sigma_n^2=1$. Both variants use $q=10$ phase qubits, the guard band $\nu=1/16$, $\alpha_0=1.05\,\lambda_1$, the rectangular window, $M=M_K=2\times10^4$ shots per candidate location, and the logistic width $\beta=0.2$; all methods use $\rho_{\rm nms}=0.5$ and $\rho_{\rm fit}=0.9$. For estimation, every method returns $K$ peaks and NF-MUSIC is given the true $K$, so that the comparison isolates the pseudo-spectrum from errors in the model order. Each sweep varies one parameter of the baseline $(N,K,L)=(64,5,100)$ at an SNR of $0$~dB, and Table~\ref{tab:sweeps} lists the plotted values.

Each sweep draws its own scenes. The baseline entries of the three sweeps therefore differ within the Monte Carlo spread: the azimuth NMSE of NF-MUSIC is $4.6\times10^{-6}$, $9.3\times10^{-6}$, and $4.1\times10^{-6}$ in the $N$, $K$, and $L$ sweeps, respectively. In azimuth, this spread is dominated by occasional source-association errors among the five sources, each of which contributes an error of several degrees.

The edge-based filters of both variants act on the sample eigenvalues relative to the Marchenko--Pastur edge $\lambda_+=\sigma_n^2(1+\sqrt{N/L})^2$. A useful reference is the two-source case: for normalized steering vectors with coherence $\zeta=|\langle a_1|a_2\rangle|$ and equal powers $p=N\sigma_n^2\snr/K$, the two signal eigenvalues of the population covariance $\bm R_y$ are $\sigma_n^2+(N\snr/K)(1\pm \zeta)$. The scene generator admits $\zeta^2\le0.5$, so the smaller eigenvalue can be as low as $\sigma_n^2+(N\snr/K)(1-\sqrt{0.5})\approx\sigma_n^2+0.29\,N\snr/K$. This bound explains most of the differences between the variants and NF-MUSIC in the sweeps below.

\begin{figure*}[ht!]
\centering
\begin{minipage}{0.44\textwidth}\centering
\includegraphics[width=\linewidth]{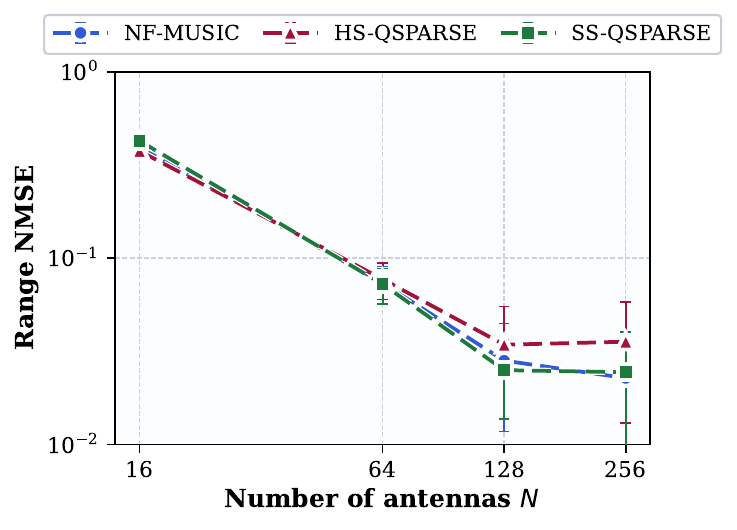}\\[-1pt]{\footnotesize (a)}
\end{minipage}\hfill
\begin{minipage}{0.44\textwidth}\centering
\includegraphics[width=\linewidth]{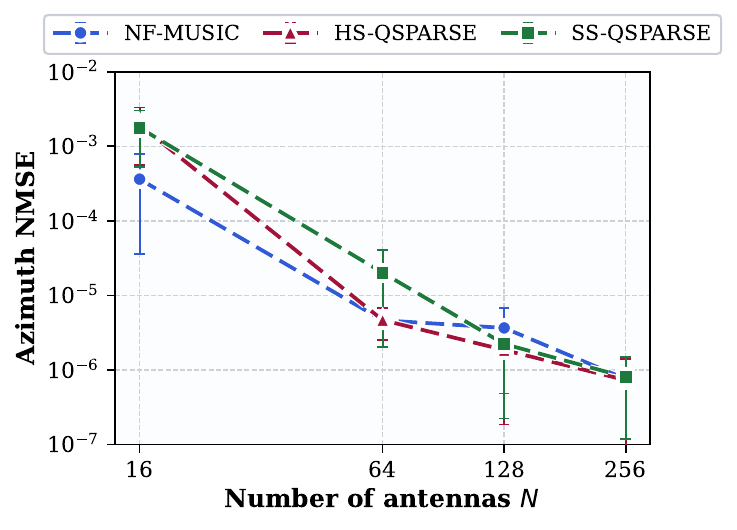}\\[-1pt]{\footnotesize (b)}
\end{minipage}
\caption{(a) Range and (b) azimuth NMSE versus the number of antennas $N\in\{16,64,128,256\}$ ($K=5$, $L=100$, $0$~dB). The range interval scales with the Rayleigh distance $r_{\rm R}$; $400$ scenes per point for $N\le64$ and $100$ for $N\ge128$; $95\%$ confidence intervals.}
\label{fig:sweep_n}
\end{figure*}

\subsection{Array Size}
Fig.~\ref{fig:sweep_n} varies $N$ while the range interval scales with $r_{\rm R}\propto N^2$, so that every array covers the same portion of its radiative near field. At $N=16$, the azimuth NMSE of both variants ($1.9\times10^{-3}$ for \HS{} and $1.8\times10^{-3}$ for \SSQ) is about five times that of NF-MUSIC ($3.6\times10^{-4}$). Here $N\snr/K=3.2$ and $\lambda_+=1.96$, so the smaller eigenvalue of a coherent source pair can approach $1.9$, that is, the edge. The hard filter then removes that component and the logistic filter attenuates it, whereas NF-MUSIC retains it because it is given the true $K$. At $N=64$, the same bound gives $4.7$, well above $\lambda_+=3.24$, and \HS{} matches NF-MUSIC ($4.67$ versus $4.64\times10^{-6}$). The larger value of \SSQ{} at $N=64$ ($2.0\times10^{-5}$) comes from a few association errors and lies within the spread of the baseline point discussed above. From $N=128$ onward, the three methods agree within a factor of two in azimuth and within $10\%$ at $N=256$ ($7.3$ to $8.0\times10^{-7}$).

The range NMSE decreases from about $0.4$ at $N=16$ to between $0.023$ and $0.036$ at $N=256$. The decrease is slow because the range interval grows with $r_{\rm R}$, and by (36), $\mathrm{CRB}_r/r^2\propto r^2/N^5\propto N^{-1}$. Between $N=128$ and $N=256$, the range NMSE of \HS{} remains at $0.034$ to $0.036$, $1.6$ times that of NF-MUSIC at $N=256$, whereas \SSQ{} stays within $8\%$ of NF-MUSIC. With $q$ fixed at $10$, the spectral dynamic range grows with $N\snr/K$, and the leakage term of Lemma~2 grows accordingly; the range coordinate, along which the ambiguity function decays slowly, is the first to reflect such perturbations of the pseudo-spectrum. With $100$ scenes per point, we do not separate this effect from the Monte Carlo spread.

\begin{figure*}[ht!]
\centering
\begin{minipage}{0.44\textwidth}\centering
\includegraphics[width=\linewidth]{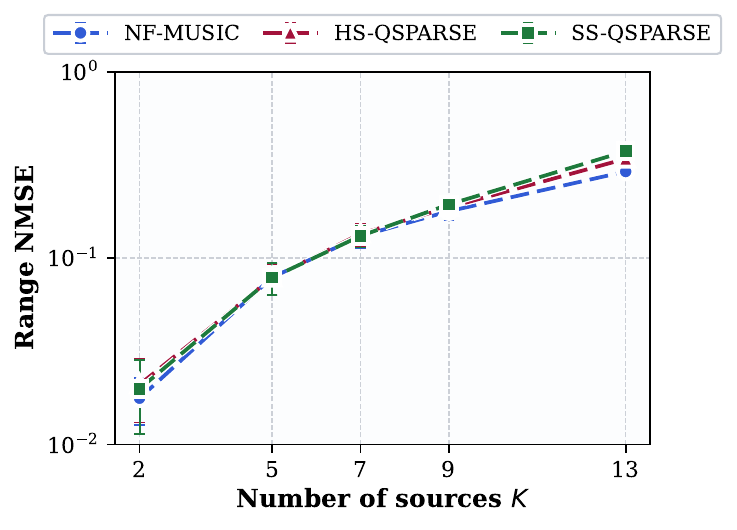}\\[-1pt]{\footnotesize (a)}
\end{minipage}\hfill
\begin{minipage}{0.44\textwidth}\centering
\includegraphics[width=\linewidth]{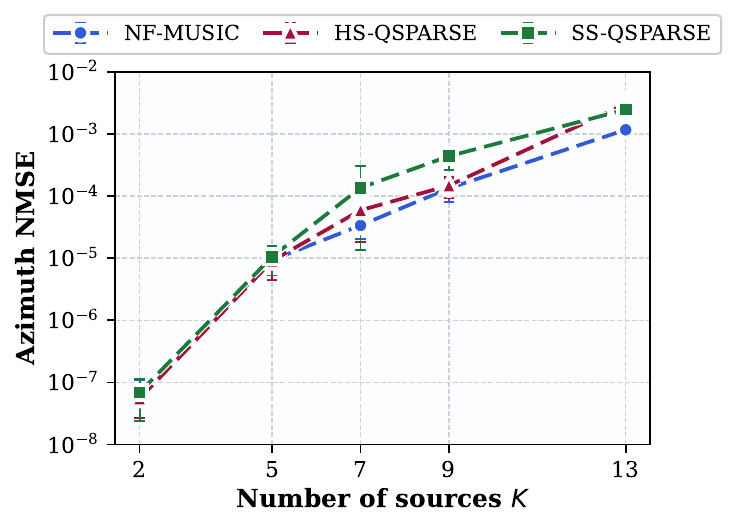}\\[-1pt]{\footnotesize (b)}
\end{minipage}
\caption{(a) Range and (b) azimuth NMSE versus the number of sources $K\in\{2,5,7,9,13\}$ ($N=64$, $L=100$, $0$~dB, $400$ scenes per point, $95\%$ confidence intervals).}
\label{fig:sweep_k}
\end{figure*}

\subsection{Number of Sources}
Fig.~\ref{fig:sweep_k} varies $K$ at a fixed total SNR, so the per-source eigenvalue $N\snr/K$ decreases from $32$ at $K=2$ to $4.9$ at $K=13$. For $K\le5$, the three methods agree within $30\%$ in both coordinates; at $K=2$, the azimuth NMSE lies between $5.5$ and $6.9\times10^{-8}$. For $K\ge7$, the methods separate. At $K=13$, the azimuth NMSE is $1.2\times10^{-3}$ for NF-MUSIC, $3.0\times10^{-3}$ for \HS, and $2.5\times10^{-3}$ for \SSQ, and the range NMSE is $0.29$, $0.34$, and $0.38$, respectively. At $K=13$, the two-source bound gives $1+0.29\times4.9\approx2.4$, below $\lambda_+=3.24$; with many closely spaced sources, some signal eigenvalues fall below the edge, and every edge-based rule misses them, as quantified by $\eta_{\rm s}$ in (24). NF-MUSIC, which is given the true $K$, does not incur this loss. The gap is therefore a property of the edge-based model order, not of the quantum readout.

\begin{figure*}[ht!]
\centering
\begin{minipage}{0.44\textwidth}\centering
\includegraphics[width=\linewidth]{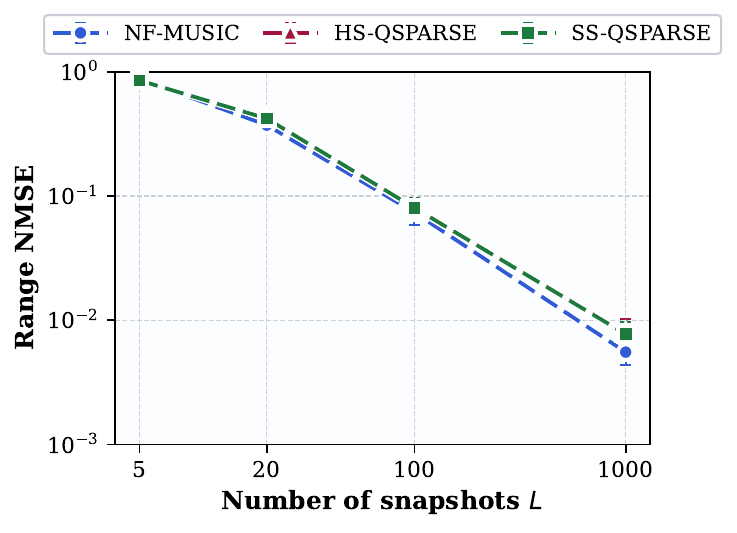}\\[-1pt]{\footnotesize (a)}
\end{minipage}\hfill
\begin{minipage}{0.44\textwidth}\centering
\includegraphics[width=\linewidth]{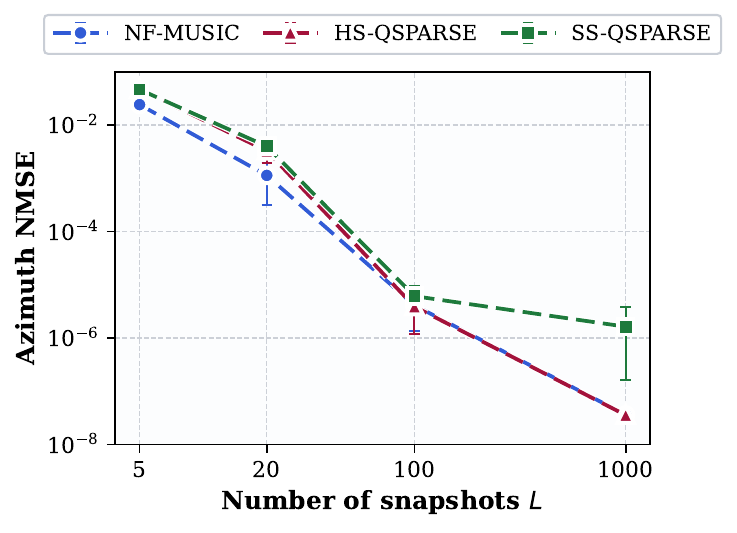}\\[-1pt]{\footnotesize (b)}
\end{minipage}
\caption{(a) Range and (b) azimuth NMSE versus the number of snapshots $L\in\{5,20,100,1000\}$ ($N=64$, $K=5$, $0$~dB, $400$ scenes per point, $95\%$ confidence intervals).}
\label{fig:sweep_l}
\end{figure*}

\subsection{Number of Snapshots}
Fig.~\ref{fig:sweep_l} varies $L$, which moves the edge from $\lambda_+=20.9$ at $L=5$ to $7.8$ at $L=20$, $3.24$ at $L=100$, and $1.57$ at $L=1000$. At $L=5<N$, the sample covariance matrix has rank five. Since $K=L=5$, this point violates the identifiability condition (16), $K<\min(N,L)$: the sample noise subspace is the null space of $\widehat{\bm R}$ and carries no information about the sources. It is included only to show the behavior beyond that limit. The range NMSE of all methods is between $0.85$ and $0.87$, and both variants remain within a factor of two of NF-MUSIC in azimuth ($4.7$ versus $2.4\times10^{-2}$). At $L=20$, the edge still lies above the smaller signal eigenvalues of coherent pairs, and the azimuth NMSE of \HS{} and \SSQ{} is $2.9$ and $3.5$ times that of NF-MUSIC. At $L=100$, the three methods agree within a factor of $1.5$ in azimuth and $1.1$ in range.

At $L=1000$, \HS{} matches NF-MUSIC in azimuth ($3.57$ versus $3.62\times10^{-8}$), whereas \SSQ{} saturates at $1.6\times10^{-6}$. For $L\gg N$, the noise eigenvalues concentrate near $\sigma_n^2$, and $\lambda_+$ approaches the upper end of the noise bulk. The logistic weights of the noise eigenvalues then range from $0.04$ to $0.5$, which is a spread $\upsilon$ in (25). This spread perturbs the peak locations, and it decreases only as $\sqrt{N/L}/\beta$. A smaller $\beta$ at large $L$, or the hard filter, removes this floor. In range, both variants are within a factor of $1.42$ of NF-MUSIC at $L=1000$ ($7.7$ to $7.9\times10^{-3}$ versus $5.5\times10^{-3}$).

\begin{table}[ht!]
\centering
\caption{NMSE values of Figs.~\ref{fig:sweep_n}--\ref{fig:sweep_l} (MU: NF-MUSIC, HS: \HS, SS: \SSQ). Each block is one sweep around the baseline $(N,K,L)=(64,5,100)$ at $0$~dB.}
\label{tab:sweeps}
\footnotesize
\setlength{\tabcolsep}{3pt}
\begin{tabular}{@{}l ccc ccc@{}}
\toprule
& \multicolumn{3}{c}{Range NMSE} & \multicolumn{3}{c}{Azimuth NMSE}\\
\cmidrule(lr){2-4}\cmidrule(l){5-7}
& MU & HS & SS & MU & HS & SS\\
\midrule
$N=16$  & 3.93e-1 & 3.76e-1 & 4.26e-1 & 3.63e-4 & 1.94e-3 & 1.77e-3\\
$N=64$  & 7.35e-2 & 7.71e-2 & 7.25e-2 & 4.64e-6 & 4.67e-6 & 2.02e-5\\
$N=128$ & 2.82e-2 & 3.43e-2 & 2.51e-2 & 3.66e-6 & 1.86e-6 & 2.23e-6\\
$N=256$ & 2.27e-2 & 3.56e-2 & 2.44e-2 & 7.57e-7 & 7.31e-7 & 8.04e-7\\
\midrule
$K=2$  & 1.77e-2 & 2.10e-2 & 1.99e-2 & 6.74e-8 & 5.49e-8 & 6.90e-8\\
$K=5$  & 7.89e-2 & 7.85e-2 & 7.86e-2 & 9.31e-6 & 9.06e-6 & 1.06e-5\\
$K=7$  & 1.31e-1 & 1.35e-1 & 1.32e-1 & 3.37e-5 & 5.90e-5 & 1.36e-4\\
$K=9$  & 1.79e-1 & 1.88e-1 & 1.94e-1 & 1.34e-4 & 1.48e-4 & 4.38e-4\\
$K=13$ & 2.92e-1 & 3.41e-1 & 3.75e-1 & 1.16e-3 & 3.03e-3 & 2.46e-3\\
\midrule
$L=5$    & 8.74e-1 & 8.65e-1 & 8.51e-1 & 2.42e-2 & 4.73e-2 & 4.63e-2\\
$L=20$   & 3.72e-1 & 4.22e-1 & 4.20e-1 & 1.13e-3 & 3.27e-3 & 3.99e-3\\
$L=100$  & 7.37e-2 & 7.92e-2 & 8.03e-2 & 4.11e-6 & 3.88e-6 & 6.11e-6\\
$L=1000$ & 5.54e-3 & 7.88e-3 & 7.74e-3 & 3.62e-8 & 3.57e-8 & 1.63e-6\\
\bottomrule
\end{tabular}
\end{table}

\section{Values Behind Figs.~4--6}
\label{sec:values}
\subsection{Accuracy Versus SNR (Fig.~4)}
Table~\ref{tab:snr} lists the NMSE values of Fig.~4. From $0$~dB upward, the range NMSE of \HS{} is $1.14$, $1.09$, $1.59$, and $2.71$ times that of NF-MUSIC at $0$, $5$, $10$, and $15$~dB, and that of \SSQ{} is $0.93$, $1.11$, $1.14$, and $2.13$ times. The two variants stay within the confidence intervals of NF-MUSIC up to $5$~dB, and the ratio grows above $5$~dB, in line with the high-SNR floor of the variants discussed in Section~\ref{subsec:bound}. At $-15$~dB, all range NMSEs are of order one and the variants are nominally lower than NF-MUSIC; in this threshold region the estimates are dominated by spurious peaks, and the ordering carries no information. In azimuth, the NMSE of every method decreases monotonically with SNR, and the $95\%$ confidence intervals of the three methods overlap from $-5$ to $5$~dB, although the means differ by more than a factor of ten at $-5$~dB ($5.3\times10^{-5}$ for \HS{} and $6.1\times10^{-4}$ for \SSQ) and by up to a factor of $2.9$ at $0$~dB. With five sources, one association error of a few degrees outweighs hundreds of correctly associated estimates with errors of a few hundredths of a degree, so the azimuth NMSE at these SNRs is governed largely by the number of such errors in the $400$ scenes. At $5$~dB, the three methods lie between $2.8$ and $3.9\times10^{-6}$. Above $5$~dB, NF-MUSIC and \SSQ{} continue to decrease and reach $2.2\times10^{-8}$ and $2.0\times10^{-8}$ at $15$~dB, whereas \HS{} reaches $2.5\times10^{-6}$ at $10$~dB and $9.3\times10^{-7}$ at $15$~dB. With $q=10$ fixed, the bin width $\alpha/Q$ grows with $N\snr/K$ and reaches about $0.5\sigma_n^2$ at $15$~dB, so noise eigenvalues within a few bins of $\lambda_+$ cross the hard comparator threshold, which is the leakage quantified by (27) in Lemma~2. The logistic filter varies smoothly across $\lambda_+$, and \SSQ{} is not affected in the same way.

\begin{table}[ht!]
\centering
\caption{NMSE values of Fig.~4 ($N=64$, $K=5$, $L=100$, $M=2\times10^4$, $400$ scenes per point).}
\label{tab:snr}
\footnotesize
\setlength{\tabcolsep}{3pt}
\begin{tabular}{@{}r ccc ccc@{}}
\toprule
& \multicolumn{3}{c}{Range NMSE} & \multicolumn{3}{c}{Azimuth NMSE}\\
\cmidrule(lr){2-4}\cmidrule(l){5-7}
SNR (dB) & MU & HS & SS & MU & HS & SS\\
\midrule
$-15$ & 1.39e0  & 1.03e0  & 1.13e0  & 5.10e-2 & 7.41e-2 & 4.62e-2\\
$-10$ & 8.05e-1 & 9.38e-1 & 7.69e-1 & 1.51e-2 & 4.69e-2 & 1.99e-2\\
$-5$  & 2.66e-1 & 2.85e-1 & 2.98e-1 & 3.31e-4 & 5.34e-5 & 6.13e-4\\
$0$   & 8.54e-2 & 9.70e-2 & 7.95e-2 & 1.66e-5 & 1.26e-5 & 5.79e-6\\
$5$   & 2.09e-2 & 2.27e-2 & 2.33e-2 & 3.36e-6 & 3.90e-6 & 2.80e-6\\
$10$  & 6.72e-3 & 1.07e-2 & 7.63e-3 & 3.12e-7 & 2.49e-6 & 7.23e-7\\
$15$  & 2.15e-3 & 5.82e-3 & 4.57e-3 & 2.16e-8 & 9.29e-7 & 2.00e-8\\
\bottomrule
\end{tabular}
\end{table}

\subsection{Detection Performance (Fig.~5)}
Table~\ref{tab:pd} lists the detection probability $P_{\rm D}$ at $P_{\rm FA}=10^{-2}$ and the number of declared peaks per scene that fall outside the detection gates (FP). Each detector uses its own statistic and its own threshold $\gamma$, calibrated on $6000$ noise-only scenes. The thresholds are not comparable across methods because the statistics differ. NF-MUSIC compares $\lambda_i/\sigma_n^2$ with $\gamma_\lambda=3.286$ at $P_{\rm FA}=10^{-2}$ and $3.396$ at $10^{-3}$; these values lie $1.4\%$ and $4.8\%$ above $\lambda_+=3.24$, so the calibrated largest-eigenvalue test is close to the Marchenko--Pastur edge that both variants use. The variants compare their pseudo-spectra with $\gamma=0.1046$ (\HS) and $0.1309$ (\SSQ) at $10^{-2}$, and with $0.1345$ and $0.1441$ at $10^{-3}$. The higher threshold of \SSQ{} reflects the common-mode offset of the logistic filter, (25). On $2000$ fresh noise-only scenes, the empirical false-alarm rates are those given in Section~V-D.

From $-5$~dB upward, $P_{\rm D}$ and FP at $P_{\rm FA}=10^{-3}$ are identical to those at $10^{-2}$. In this regime, the declared sources are limited by the model-order estimate and the gates, not by $\gamma$. \SSQ{} declares $3.8$ to $5.5$ peaks per scene outside the gates from $-10$~dB upward, because its soft model-order estimate accumulates the weights of the noise eigenvalues and satisfies $\widehat K\ge K$ (Section~III-E). The same mechanism gives \SSQ{} its higher $P_{\rm D}$ at $-15$ and $-10$~dB. The FP count of \HS{} decreases to $0.59$ at $10$~dB and rises to $1.33$ at $15$~dB, whereas that of NF-MUSIC keeps decreasing to $0.14$. At $15$~dB, the bin width $\alpha/Q$ reaches $0.5\sigma_n^2$, and noise eigenvalues within a few bins of $\lambda_+$ are counted as signal by the hard comparator; this is the regime in which (28) calls for more phase qubits.

\begin{table}[ht!]
\centering
\caption{Detection results of Fig.~5 ($N=64$, $K=5$, $L=100$): $P_{\rm D}$ at $P_{\rm FA}=10^{-2}$ and declared peaks per scene outside the detection gates (FP).}
\label{tab:pd}
\footnotesize
\setlength{\tabcolsep}{3pt}
\begin{tabular}{@{}r ccc ccc@{}}
\toprule
& \multicolumn{3}{c}{$P_{\rm D}$} & \multicolumn{3}{c}{FP per scene}\\
\cmidrule(lr){2-4}\cmidrule(l){5-7}
SNR (dB) & MU & HS & SS & MU & HS & SS\\
\midrule
$-15$ & 0.006 & 0.007 & 0.062 & 0.23 & 0.24 & 1.71\\
$-10$ & 0.138 & 0.143 & 0.234 & 1.73 & 1.89 & 4.28\\
$-5$  & 0.485 & 0.489 & 0.482 & 2.54 & 2.52 & 5.48\\
$0$   & 0.687 & 0.685 & 0.683 & 1.56 & 1.58 & 4.62\\
$5$   & 0.837 & 0.822 & 0.828 & 0.81 & 0.90 & 3.96\\
$10$  & 0.933 & 0.923 & 0.923 & 0.34 & 0.59 & 3.83\\
$15$  & 0.972 & 0.958 & 0.959 & 0.14 & 1.33 & 4.30\\
\bottomrule
\end{tabular}
\end{table}

\subsection{Single-Source Accuracy Against the Bounds (Fig.~6)}
\label{subsec:bound}
Fig.~6 uses $K=1$, $N=64$, $L=100$, $M=2\times10^4$, and $1000$ scenes per point. The ratio $\mathrm{QCRB}/\mathrm{CRB}$ of (38) is $1.0000$ up to $0$~dB, at most $1.0001$ up to $10$~dB, $1.0005$ at $15$~dB, and $1.0015$ at $20$~dB, so the two bounds coincide on the scale of the figure. Between consecutive $5$~dB steps, the azimuth CRB decreases by a factor of $3.0$ to $3.3$ from $-5$~dB upward, close to the factor $10^{0.5}=3.16$ of an inverse-SNR law; the steeper decrease at lower SNR (factors $4.0$ and $3.7$) reflects the term of the stochastic CRB that is quadratic in $1/\snr$. The range CRB behaves in the same way, decreasing from $0.295$ at $-15$~dB to $7.5\times10^{-5}$ at $20$~dB.

In azimuth, the NMSE of the three methods is $1.03$ to $1.16$ times the CRB from $-10$ to $5$~dB. The ratio then grows to $1.25$ to $1.42$ at $10$~dB, $1.7$ to $2.2$ at $15$~dB, and $3.3$ (NF-MUSIC), $4.6$ (\HS), and $5.1$ (\SSQ) at $20$~dB. In range, the ratio is $1.2$ to $1.6$ from $-10$ to $0$~dB. From $15$~dB onward, the range NMSE saturates at $4.3\times10^{-4}$ for NF-MUSIC and at $1.4$ to $2.1\times10^{-3}$ for the variants, which is $5.7$ times the CRB for NF-MUSIC and $23$ to $27$ times for the variants at $20$~dB. The NF-MUSIC floor is a bias of the shared grid-and-fit extraction with $12$ range cells and refinement within one cell; it does not decrease with SNR. The higher floor of the variants is consistent with the shot-noise term in (22) and with the leakage term of Lemma~2, whose dynamic range grows with $N\snr$. Because the QCRB coincides with the CRB, neither floor is a limit of the quantum readout at this shot budget; both are limits of the extraction and of the finite phase precision $q=10$.

\section{Hardware Experiment}
\label{sec:hw}
\begin{figure*}[ht!]
\centering
\includegraphics[width=0.9\textwidth]{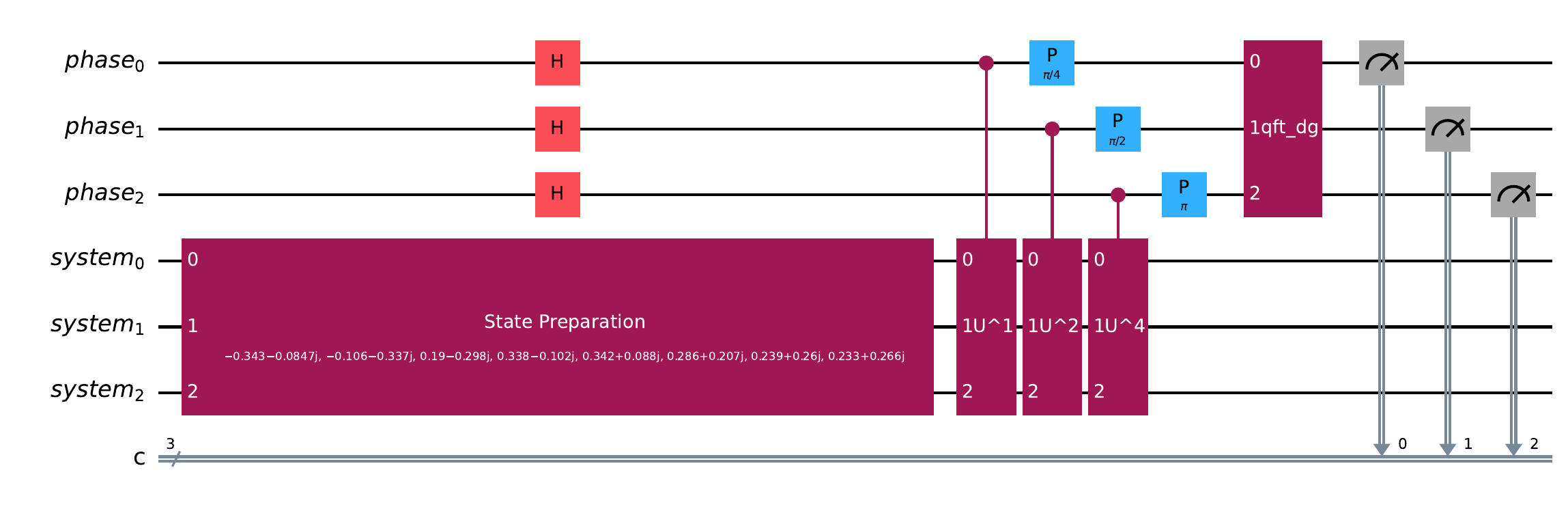}
\caption{Logical circuit for one candidate location, $(r,\theta)=(0.097~\mathrm{m},10^\circ)$, of the $K=3$ scene: three phase qubits and three system qubits, with the steering state as the only input to the system register.}
\label{fig:logical}
\end{figure*}

\subsection{Configuration}
The experiment ran on the IBM quantum processor \texttt{ibm\_marrakesh} ($156$ qubits) through Qiskit Runtime with the Sampler~V2 primitive. The array has $N=8$ antennas with $d=\lambda_c/2$ at $f_c=28$~GHz, that is, an aperture of $3.75$~cm and a Rayleigh distance $r_{\rm R}=0.26$~m. The data consist of $L=64$ snapshots at an SNR of $10$~dB with $\sigma_n^2=1$, and the sample covariance matrix of each scene is formed once and shared by the hardware circuits, the noiseless simulation, and NF-MUSIC. QPE uses $q=3$ phase qubits, the guard band $\nu=1/8$, $\alpha_0=1.05\,\lambda_1$, and the rectangular window. Both spectral filters are sampled: the phase-register outcome is measured, and the filter weight, the hard threshold at $\lambda_+$ or the logistic function with $\beta=0.2$, is applied classically. Each circuit therefore has six qubits, three in the phase register and $n_s=3$ in the system register, and no ancilla qubit.

The search grid has $29$ angles from $-70^\circ$ to $70^\circ$ in steps of $5^\circ$ and three ranges, $0.25$, $0.097$, and $0.06$~m, uniformly spaced in $1/r$, which gives $87$ circuits per scene and $174$ circuits in total. The transpiler used the preset pass manager at optimization level~$3$ and placed the registers on physical qubits $97$, $107$, and $108$ (phase qubits $2$, $1$, and $0$) and $110$, $109$, and $118$ (system qubits $0$, $1$, and $2$). The sampler applied dynamical decoupling with the XpXm sequence and Pauli twirling of the two-qubit gates. Each circuit was executed with $10^4$ shots, and the complete run used about $9$~min of QPU time.

For $M<10^4$ shots per candidate location, we draw $M$ of the recorded shots with replacement, which is a multinomial draw from the measured outcome histogram, and repeat this $200$ times per point to obtain the mean NMSE and its $95\%$ confidence interval. Every method then returns $K$ peaks with the suppression rule (15) at coherence $0.5$, followed by a three-point parabolic refinement in $\theta$ and $1/r$ and Hungarian association with the true sources.

With $Q=8$ and $\nu=1/8$, the guard band is $D_\nu=\nu Q=1$ bin, below the value $D_\nu\ge2$ assumed in Lemma~2, so the leakage bounds of Lemma~2 do not apply to this experiment. The check that the three-qubit phase register suffices is empirical: with exact outcome probabilities, the $q=3$ circuits reproduce the NF-MUSIC NMSE to within $1\%$ (Section~\ref{sec:hw}-E).

\subsection{Scenes}
Table~\ref{tab:scenes} lists the true source positions. All positions lie inside $r_{\rm R}$ and off the search grid in both angle and range. The angular spacing between adjacent sources is $22.5^\circ$ for $K=6$ and at least $32.4^\circ$ for $K=3$, compared with a Rayleigh resolution (first null of the beam pattern) of $\arcsin(2/N)\approx14.5^\circ$ at broadside. The six-source scene is therefore the harder case, since the main lobes of adjacent sources overlap more and their peaks are separated by only four to five grid cells.

\begin{table}[ht!]
\centering
\caption{True source positions $(r,\theta)$ of the two hardware scenes.}
\label{tab:scenes}
\footnotesize
\begin{tabular}{@{}cl@{}}
\toprule
$K$ & $(r~[\mathrm{m}],\,\theta~[^\circ])$\\
\midrule
$3$ & $(0.080,-31.3)$, $(0.150,8.8)$, $(0.110,41.2)$\\
$6$ & $(0.070,-53.8)$, $(0.180,-31.3)$, $(0.100,-8.8)$,\\
    & $(0.140,13.7)$, $(0.085,36.2)$, $(0.120,58.7)$\\
\bottomrule
\end{tabular}
\end{table}

\subsection{Circuits and Transpilation}
Fig.~\ref{fig:logical} shows the logical circuit for one candidate location, $(r,\theta)=(0.097~\mathrm{m},10^\circ)$ of the $K=3$ scene. The steering state is loaded into the three system qubits by a generic state-preparation routine; its eight complex amplitudes are printed inside the block. Hadamard gates place the phase register in uniform superposition, and the controlled powers $\bm U_R$, $\bm U_R^2$, and $\bm U_R^4$ are applied as dense controlled three-qubit unitaries. The phase gates $P(\pi/4)$, $P(\pi/2)$, and $P(\pi)$ on the phase qubits implement the offset of the guard-banded phase mapping. The inverse quantum Fourier transform and the measurement of the three phase qubits complete the circuit. The system register is never measured, and no eigenstate of $\bm U_R$ is prepared at any point.

\begin{figure*}[p]
\centering
\includegraphics[height=0.84\textheight,keepaspectratio]{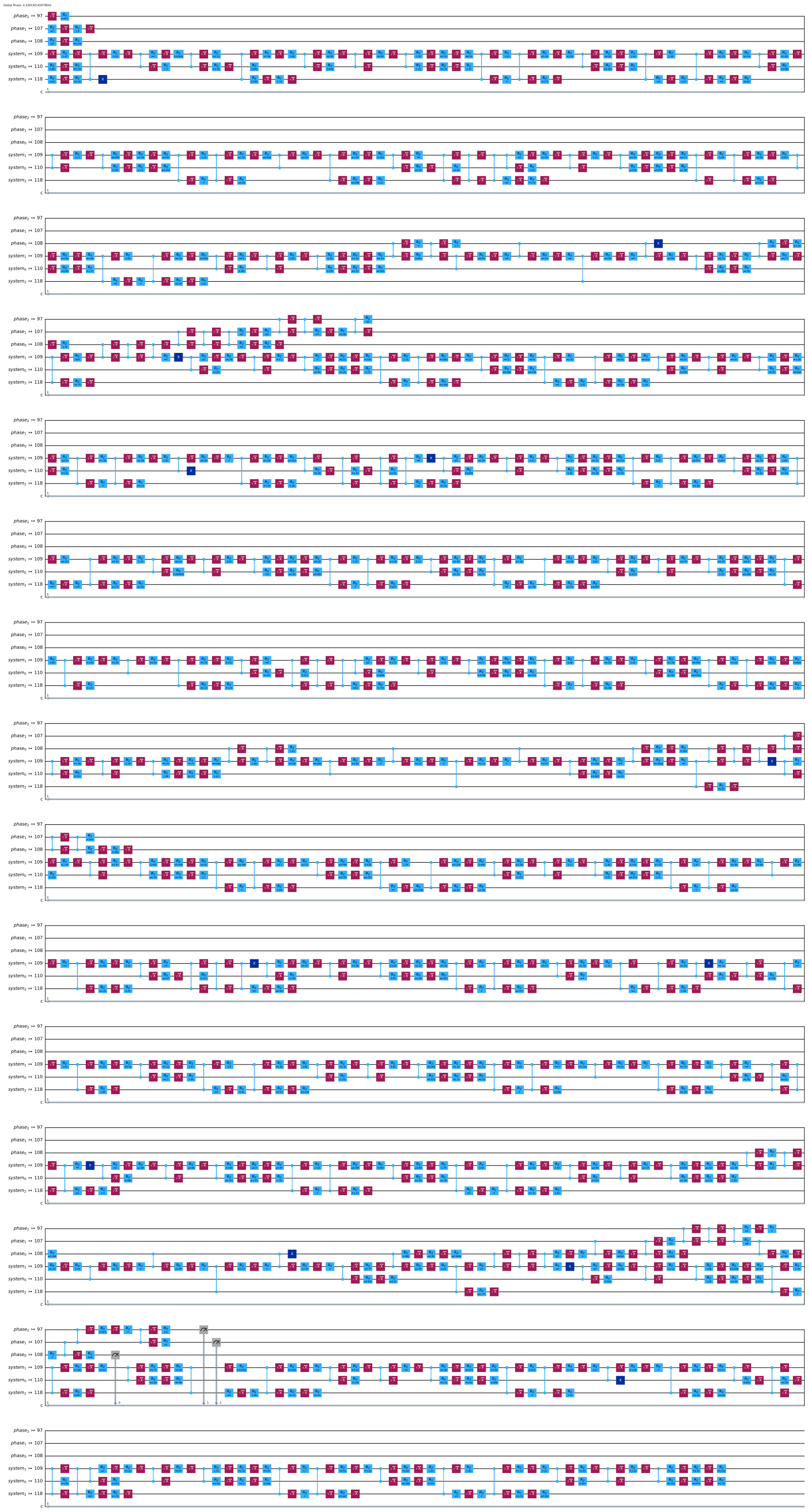}
\caption{Circuit of Fig.~\ref{fig:logical} transpiled for \texttt{ibm\_marrakesh} (optimization level~$3$; native gates $\sqrt X$, $R_Z$, $X$, and CZ; physical qubits as given in Section~\ref{sec:hw}-A; folded every $60$ layers).}
\label{fig:transpiled}
\end{figure*}

Fig.~\ref{fig:transpiled} shows the same circuit after transpilation to the native gates $\sqrt X$, $R_Z$, $X$, and CZ of the processor. The drawing is the circuit submitted to the sampler, folded every $60$ layers; dynamical decoupling and twirling are added at run time and are not drawn. The transpiled circuits contain $231$ or $232$ two-qubit gates (median $231$) and have depths of $880$ to $890$. Most of the two-qubit gates come from the three controlled unitaries and the state preparation, which act on the three system qubits; the inverse QFT on three qubits needs only a few. All $174$ circuits share this structure because only the state-preparation angles and the controlled unitaries change with the candidate location and the scene. The cost of the dense controlled powers grows as $\mathcal{O}(4^{n_s})$, which is what restricts the experiment to $N=8$.

\subsection{Hardware Results}
Table~\ref{tab:hw_results} lists the hardware NMSE of Fig.~7(a) together with the range NMSE, which the main paper reports in one sentence. For $K=3$, the azimuth NMSE decreases by more than two orders of magnitude, from $7.6\times10^{-3}$ at $M=50$ to $2.2\times10^{-5}$ (\HS) and $2.4\times10^{-5}$ (\SSQ) at $M=10^4$. Most of the decrease occurs below $500$ shots, where wrongly placed peaks disappear; the slower decrease beyond $500$ shots reflects the refinement of correctly placed peaks. The two filters differ at $M=100$, where the confidence intervals are wide because a few resamples contain an association error. For $K=6$, the azimuth NMSE decreases slowly up to $2\times10^3$ shots and by a factor of $34$ (\HS) between $2\times10^3$ and $10^4$ shots. With overlapping main lobes, the pseudo-spectrum values of adjacent sources differ by little, and the shot noise must fall below this difference before the six peaks are separated reliably.

The range NMSE does not decrease with $M$: it lies between $0.51$ and $0.60$ for $K=3$ and between $0.62$ and $0.85$ for $K=6$. With an aperture of $3.75$~cm and three range cells, the pseudo-spectrum is nearly flat across the range grid, so the aperture and the range grid limit the range estimate. For this reason, the main paper characterizes the range accuracy with the $64$-element simulations.

\begin{table}[ht!]
\centering
\caption{Hardware NMSE versus the number of shots per candidate location ($N=8$, $q=3$, $L=64$, $10$~dB; mean over $200$ resamples).}
\label{tab:hw_results}
\footnotesize
\setlength{\tabcolsep}{2.5pt}
\begin{tabular}{@{}r cccc cccc@{}}
\toprule
& \multicolumn{4}{c}{Azimuth NMSE} & \multicolumn{4}{c}{Range NMSE}\\
\cmidrule(lr){2-5}\cmidrule(l){6-9}
& \multicolumn{2}{c}{$K=3$} & \multicolumn{2}{c}{$K=6$} & \multicolumn{2}{c}{$K=3$} & \multicolumn{2}{c}{$K=6$}\\
$M$ & HS & SS & HS & SS & HS & SS & HS & SS\\
\midrule
$50$    & 7.58e-3 & 6.87e-3 & 1.90e-2 & 1.57e-2 & 0.590 & 0.533 & 0.719 & 0.623\\
$100$   & 7.89e-4 & 2.99e-3 & 1.51e-2 & 1.39e-2 & 0.603 & 0.517 & 0.702 & 0.679\\
$200$   & 7.34e-4 & 7.94e-4 & 1.26e-2 & 1.17e-2 & 0.582 & 0.540 & 0.718 & 0.728\\
$500$   & 9.67e-5 & 9.48e-5 & 8.52e-3 & 8.03e-3 & 0.559 & 0.507 & 0.807 & 0.753\\
$10^3$  & 5.34e-5 & 5.53e-5 & 4.42e-3 & 4.82e-3 & 0.568 & 0.509 & 0.853 & 0.823\\
$2\!\cdot\!10^3$ & 4.20e-5 & 4.25e-5 & 3.54e-3 & 2.88e-3 & 0.522 & 0.531 & 0.832 & 0.838\\
$5\!\cdot\!10^3$ & 2.73e-5 & 2.58e-5 & 9.24e-4 & 7.78e-4 & 0.544 & 0.545 & 0.826 & 0.847\\
$10^4$  & 2.24e-5 & 2.41e-5 & 1.03e-4 & 3.64e-4 & 0.545 & 0.581 & 0.822 & 0.808\\
\bottomrule
\end{tabular}
\end{table}

\subsection{Comparison With the Noiseless Simulation}
Table~\ref{tab:hw_sim} lists the simulated values of Fig.~7(b) for $K=3$. The noiseless simulation executes the same logical circuits; its outcome probabilities match those of the circuits submitted to the transpiler to numerical precision. It uses the same shot sweep, resampling, and extraction as the hardware. NF-MUSIC uses the signal projector of the same sample covariance matrix on the same grid and no shots, and reaches $4.34\times10^{-6}$. With exact outcome probabilities, that is, infinitely many shots, the $q=3$ hard-threshold pseudo-spectrum gives $4.31\times10^{-6}$. Three qubits of phase precision therefore suffice in this scene, and the gap between the simulation and NF-MUSIC is due to the finite number of shots.

The simulated NMSE decreases from $5.8\times10^{-5}$ at $M=50$ to $7.9\times10^{-6}$ at $M=10^4$, and the two filters agree within $9\%$ at every $M$. Above $2\times10^3$ shots, the decrease slows. Every point resamples the same record of $10^4$ shots per circuit, so the sampling error of that record is common to all resamples and does not average out. The hardware NMSE at $M=10^4$ ($2.2\times10^{-5}$) lies between the simulated values at $M=100$ and $M=200$. At a depth of about $900$, device noise therefore costs a factor of $50$ to $100$ in the number of shots, which agrees with the affine noise model (32): the noise preserves the maximizers and multiplies the shot requirement by $\varpi^{-2}$.

\begin{table}[ht!]
\centering
\caption{Azimuth NMSE of the noiseless simulation for $K=3$ (same circuits, shots, resampling, and extraction as Table~\ref{tab:hw_results}). NF-MUSIC: $4.34\times10^{-6}$; exact probabilities: $4.31\times10^{-6}$.}
\label{tab:hw_sim}
\footnotesize
\setlength{\tabcolsep}{6pt}
\begin{tabular}{@{}r cc@{}}
\toprule
$M$ & HS & SS\\
\midrule
$50$    & 5.80e-5 & 6.28e-5\\
$100$   & 3.34e-5 & 3.13e-5\\
$200$   & 2.08e-5 & 2.20e-5\\
$500$   & 1.35e-5 & 1.32e-5\\
$10^3$  & 1.02e-5 & 1.07e-5\\
$2\!\cdot\!10^3$ & 9.55e-6 & 9.46e-6\\
$5\!\cdot\!10^3$ & 8.21e-6 & 8.39e-6\\
$10^4$  & 7.91e-6 & 7.80e-6\\
\bottomrule
\end{tabular}
\end{table}

\section{Proofs of the Theorems}
\label{sec:proofs}
This section contains the proofs of Theorems~1--3 of the main paper. Equation numbers refer to the main paper.

\subsection{Proof of Theorem~1 (Peak Preservation)}
\label{sec:proof_peak}
Let $\varepsilon=\Delta/2-b>0$. By Hoeffding's inequality and a union bound over $\mathcal G$, the event $\mathcal E=\{|\widehat S(g)-S^{(q)}(g)|<\varepsilon\ \forall g\in\mathcal G\}$ has probability at least $1-2Ge^{-2M\varepsilon^2}\ge1-\delta$ under (29). On $\mathcal E$, $\widehat S(g^\star)>S_{\rm s}(g^\star)-b-\varepsilon$, while for every $g\notin\mathcal N$,
\begin{align*}
\widehat S(g)&<S_{\rm s}(g)+b+\varepsilon\le S_{\rm s}(g^\star)-\Delta+b+\varepsilon\\
&=S_{\rm s}(g^\star)-b-\varepsilon.
\end{align*}
Hence, no $g\notin\mathcal N$ maximizes $\widehat S$.\hfill$\blacksquare$

\subsection{Proof of Theorem~2 (Information Conservation) and of (35)}
\label{sec:proof_conservation}
The state (33) is block diagonal in the orthonormal register $\ket{\bm Y}$. With $\partial_i=\partial/\partial x_i$ for the $i$th entry of $\bm x$, let
\begin{align*}
\bm\Lambda_i=\int\partial_i\ln p(\bm Y\mid\bm x)\,\ket{\bm Y}\bra{\bm Y}\otimes\bm I\,d\bm Y.
\end{align*}
Because $\bm\sigma_{\bm Y}$ does not depend on $\bm x$,
\begin{align*}
\tfrac12(\bm\Lambda_i\bm\rho_{\bm x}+\bm\rho_{\bm x}\bm\Lambda_i)&=\int\partial_ip(\bm Y\mid\bm x)\ket{\bm Y}\bra{\bm Y}\otimes\bm\sigma_{\bm Y}\,d\bm Y\\&=\partial_i\bm\rho_{\bm x},
\end{align*}
so $\bm\Lambda_i$ is the symmetric logarithmic derivative, and the QFI matrix is $\mathrm{Re}\Tr(\bm\rho_{\bm x}\bm\Lambda_i\bm\Lambda_j)=\int p\,\partial_i\ln p\,\partial_j\ln p\,d\bm Y=[\Jm_{\bm Y}]_{ij}$, using $\Tr\bm\sigma_{\bm Y}=1$ \cite{Braunstein1994Statistical}. The classical Fisher information of any measurement of $\bm\rho_{\bm x}$ is at most the QFI \cite{Braunstein1994Statistical}, which gives (34). With adaptive measurement strategies, the outcome record $\bm Z$ has a conditional distribution $p(\bm Z\mid\bm Y)$ that does not depend on $\bm x$, so $\Jm_{\bm Y,\bm Z}=\Jm_{\bm Y}$ and $\Jm_{\bm Z}\preceq\Jm_{\bm Y}$ by the data-processing inequality.

\textit{Single source.} For $K=1$, $\bm R_y=\sigma_n^2(\bm I+s\aNF\aNF^H)$, and source power $p=s\sigma_n^2$, the stochastic CRB is $\frac{\sigma_n^2}{2L}\{\mathrm{Re}[\bm T^H\bm\Pi_a^\perp\bm T]\,p^2\aNF^H\bm R_y^{-1}\aNF\}^{-1}$ \cite{Stoica2001SCRB}. By the matrix inversion lemma, $\aNF^H\bm R_y^{-1}\aNF=1/[\sigma_n^2(1+s)]$, so $p^2\aNF^H\bm R_y^{-1}\aNF=s^2\sigma_n^2/(1+s)$, which, together with (30), gives (35). With $d=\lambda_c/2$, i.e., $k_cd=\pi$, (31) gives $F_{\theta\theta}\approx\pi^2\cos^2\theta N^2/12$ and $F_{rr}\approx\pi^2\cos^4\theta d^2N^4/(720r^4)$ for large $N$, and the approximation $(1+s)/(2Ls^2)\approx1/(2LN\snr)$ yields (36).\hfill$\blacksquare$

\subsection{Proof of Theorem~3 (Finite-Shot QCRB of the Readout)}
\label{sec:proof_finite_shot}
Since $\E[\widehat{\bm x}-\widetilde{\bm x}\mid\bm Y]=\bm 0$, the law of total covariance gives
\begin{align*}
\E[(\widehat{\bm x}-\bm x)(\widehat{\bm x}-\bm x)^{\mathsf T}]&=\E[\operatorname{Cov}(\widehat{\bm x}\mid\bm Y)]\\
&\quad+\E[(\widetilde{\bm x}-\bm x)(\widetilde{\bm x}-\bm x)^{\mathsf T}].
\end{align*}
The function $\widetilde{\bm x}(\bm Y)$ is an unbiased estimator of $\bm x$ based on snapshots, since $\E\widetilde{\bm x}=\E\widehat{\bm x}=\bm x$. Therefore, by the (classical) Cram\'er--Rao bound, the second term is lower bounded by $\Jm_{\bm Y}^{-1}=\mathrm{CRB}$. Conditioned on $\bm Y$, the ancilla outcome at a candidate location $g$ results from the projective measurement $\{\bm\Pi_g,\bm I-\bm\Pi_g\}$ with $\bm\Pi_g=\ket{a(g)}\bra{a(g)}$ performed on $\ket{u_1}$, since $|\braket{a(g)}{u_1}|^2=\bra{u_1}\bm\Pi_g\ket{u_1}$. For the shift family $\ket{a(\widetilde{\bm x}+\bm t)}$, whose QFI matrix equals $4\Fm(\widetilde{\bm x})$ \cite{Braunstein1994Statistical}, local unbiasedness and the QCRB for $M_{\rm tot}$ (possibly adaptive) measurements on independent copies \cite{Giovannetti2006Metrology} yield
\begin{align*}
\operatorname{Cov}(\widehat{\bm x}\mid\bm Y)\succeq(4M_{\rm tot}\Fm(\widetilde{\bm x}))^{-1}.
\end{align*}
Taking expectations gives (37), and substituting (35) with $\Fm(\widetilde{\bm x})\approx\Fm(\bm x)$ yields (38).\hfill$\blacksquare$

\end{document}